\documentclass[a4paper,11pt,reqno]{amsart}
\usepackage[foot]{amsaddr}
\usepackage[margin=1in,includehead,includefoot]{geometry}
\usepackage[utf8]{inputenc}
\usepackage[T1]{fontenc}
\usepackage{lmodern,microtype}
\usepackage[hidelinks]{hyperref}
\usepackage{booktabs}
\usepackage{wrapfig}
\usepackage{mathtools,amssymb,amsthm,amsmath}
\usepackage{stmaryrd}
\usepackage{graphicx}
\usepackage{enumitem}
\usepackage{thm-restate}
\usepackage{mdframed}
\usepackage{bm}
\usepackage{xpatch}
\usepackage{multirow}
\usepackage{hhline}
\usepackage{dsfont}
\usepackage{xcolor}
\usepackage{bookmark}
\usepackage{cases}
\usepackage[margin=0mm,font=small,format=plain]{caption}
\usepackage[subrefformat=parens,labelformat=parens,justification=centering]{subcaption}
\usepackage{adjustbox}
\usepackage{ragged2e}
\usepackage{xspace}
\usepackage[citestyle=numeric,style=numeric,maxbibnames=99,natbib=true]{biblatex}
\usepackage{algorithm}
\usepackage[noend]{algpseudocode}
\algrenewcommand\algorithmicrequire{\textbf{Input:}}
\algrenewcommand\algorithmicensure{\textbf{Output:}}
\algnewcommand\algorithmicforeach{\textbf{for each}}
\algdef{S}[FOR]{ForEach}[1]{\algorithmicforeach\ #1\ \algorithmicdo}
\usepackage{tikz-network}
\usepackage{blkarray}
\usepackage{pgfplots}
\usepackage{todonotes}
\usepackage{cleveref}
\usepackage{crossreftools}
\usepackage{makecell}

\pgfplotsset{compat=1.10}
\usepgfplotslibrary{fillbetween}
\usetikzlibrary{patterns}
\usetikzlibrary{decorations.pathreplacing,calligraphy}
\usetikzlibrary{decorations.pathmorphing}
\usetikzlibrary{backgrounds}
\usetikzlibrary{arrows}
\usetikzlibrary{calc}
\usetikzlibrary{plotmarks}
\usetikzlibrary{fadings}
\usetikzlibrary{matrix,decorations.pathreplacing,positioning,fit}
\usetikzlibrary{backgrounds}
\usetikzlibrary{arrows}
\usetikzlibrary{plotmarks}
\usetikzlibrary{fadings}

\vfuzz \hfuzz
\newtheorem{theorem}{Theorem}[section]
\newtheorem{corollary}[theorem]{Corollary}
\newtheorem{lemma}[theorem]{Lemma}

\theoremstyle{remark}

\theoremstyle{remark}
\newtheorem{claim}[theorem]{Claim}

\definecolor{defblue}{rgb}{0.1,0.1,0.7}
\definecolor{myblue}{RGB}{0,114,178}
\definecolor{myred}{RGB}{213,94,0}
\definecolor{myorange}{RGB}{230,159,0}
\definecolor{mylightblue}{RGB}{86,180,233}
\definecolor{mygreen}{RGB}{0,158,115}

\newcommand{\defi}[1]{\textcolor{defblue}{\emph{#1}}}

\newcommand{\cF}{\mathcal{F}}
\newcommand{\cI}{\mathcal{I}}
\newcommand{\cO}{\mathcal{O}}
\newcommand{\cG}{\mathcal{G}}
\newcommand{\cP}{\mathcal{P}}

\newcommand{\rM}{\mathrm{M}}
\newcommand{\NN}{\mathbb{N}}
\newcommand{\RR}{\mathbb{R}}
\newcommand{\EE}{\mathbb{E}}
\newcommand{\ZZ}{\mathbb{Z}}
\newcommand{\M}{\rM}
\newcommand{\PP}{\mathbb{P}}
\newcommand{\E}[1]{\EE[#1]}
\newcommand{\calI}{\cI}
\newcommand{\calF}{\cF}

\newcommand{\OPT}{\normalfont\textsc{Opt}}
\newcommand{\ALG}{\normalfont\textsc{Alg}}

\newcommand{\nicesys}{$2$-exchange systems\xspace}
\newcommand{\nicesy}{$2$-exchange system\xspace}
\newcommand{\nice}{$2$-exchange\xspace}

\newcommand{\Greedy}{\normalfont\textsc{Greedy}}
\newcommand{\bucketquota}{\normalfont\textsc{BucketQuota}}
\newcommand{\nalggreedybyagent}{\normalfont\textsc{GreedyByAgent}}
\newcommand{\nalgextendedgreedybyagent}{\normalfont\textsc{ExtendedGreedyByAgent}}
\newcommand{\nalgrandgreedybyagent}{\normalfont\textsc{RandomGreedyByAgent}}
\newcommand{\changed}[1]{#1}
\newcommand{\changednew}[1]{#1}
\newcommand{\changedarx}[1]{#1}

\begin{document}
\title{Strategyproof Mechanisms Without Money for \texorpdfstring{$2$}{2}-Exchange Systems}
\author[J.~Cembrano]{Javier Cembrano}
\address[J.~Cembrano]{Department of Industrial Engineering, Universidad de Chile, Chile}
\email{\href{mailto:javiercembrano@dii.uchile.cl}{javiercembrano@dii.uchile.cl}}

\author[M.~Klimm]{Max Klimm}
\address[M.~Klimm]{Institute for Mathematics, Technische Universität Berlin, Germany}
\email{\href{mailto:klimm@math.tu-berlin.de}{klimm@math.tu-berlin.de}}

\author[M.~Knaack]{Martin Knaack}
\address[M.~Knaack]{Institute for Mathematics, Technische Universität Berlin, Germany}
\email{\href{mailto:knaack@math.tu-berlin.de}{knaack@math.tu-berlin.de}}

\author[A.~Merino]{Arturo Merino}
\address[A.~Merino]{Department of Computer Science, Universidad de Chile, Chile}
\email{\href{mailto:amerino@dcc.uchile.cl}{amerino@dcc.uchile.cl}}
\thanks{Max Klimm and Martin Knaack were funded by the Deutsche Forschungsgemeinschaft (DFG, German Research
Foundation) under Germany's Excellence Strategy - The Berlin Mathematics
Research Center MATH+ (EXC-2046/1, EXC-2046/2, project ID: 390685689). Arturo Merino was supported by ANID FONDECYT Iniciación No. 11251528.}

\begin{abstract}
We study a mechanism design problem in which a ground set of items $E$ is distributed among self-interested agents.
The existence of an item \changed{is} private information of the agent owning it.
A mechanism takes as input a set of reported items together with their intrinsic weights and returns a feasible set of items.
A mechanism is strategyproof if no agent can increase the total weight of their items in the solution by withholding a subset of their items from the mechanism.
It is $\alpha$-approximate if the total weight of items selected is at least a $1/\alpha$-fraction of the total weight of an optimal solution.

Our main result is a \changed{$6.018$}-approximate strategyproof mechanism for feasibility constraints defined by a $2$-exchange system. 
This class of independence systems is defined by a combinatorial exchange condition and includes, for example, $b$-matchings in general graphs, intersections of strongly base-orderable matroids, and unit interval scheduling. 
This constant-factor approximation generalizes and improves over a logarithmic approximation for matchings.
We also obtain a strategyproof mechanism with logarithmic approximation for generalized assignment instances, where items represent compatibilities between jobs and machines. 
While prior work focused on the special case in which each agent controls a single job, we provide the first logarithmic approximation guarantee for the general setting in which agents may control multiple jobs. 
We finally provide improved approximation guarantees for matching instances with unit weights, beating the $2$-approximation given by a simple greedy mechanism for any finite number of agents and showing a strict separation between deterministic and randomized mechanisms for the case of two agents.
\end{abstract}

\maketitle 

\section{Introduction}

Allocating items owned by strategic agents is a fundamental problem in mechanism design.
One of the main challenges is that agents possess private information about the existence of items, while the mechanism itself does not.
To encourage all agents to truthfully disclose all relevant information, mechanism designers seek \emph{strategyproof} mechanisms, i.e., mechanisms in which each agent always weakly prefers the outcome resulting from reporting all items they hold over any outcome that could result from hiding a subset of these items.
To facilitate the design of such mechanisms, most of the mechanism design literature allows monetary payments between the mechanism and the agents.
In this context, for example, the well-known Vickrey--Clarke--Groves (VCG) mechanisms\changed{~\cite{Vickrey1961,Clarke1971,Groves1973}} are strategyproof and maximize social welfare in many practically relevant settings.

There are many settings, however, in which monetary payments are not feasible or undesirable.
This may be due to ethical, moral, legal, or practical constraints.
Notable examples include the allocation of kidney transplants\changed{~\cite{AshlagiFKP15,RothSU07}}, school or residency placements\changed{~\cite{GaleS62,AbdulkadirogluS03,Roth84}}, and political decision-making processes\changed{~\cite{Gibbard1973manipulation,Satterthwaite1975strategy}}.
These situations motivate the development of a robust theory of mechanisms without money, a research agenda put forth in a seminal paper by \changed{Procaccia and Tennenholtz~\cite{ProcacciaT13}}.

\changed{In this paper, we study a general setting with a set~$[n]$ of agents and a universe~$U=\bigcup_{a\in [n]}U_a$ of potential items, where $U_a$ denotes the set of items owned by agent $a$ and each item $e\in U$ has an intrinsic weight $w_e>0$. 
A \emph{mechanism} receives a set $E=\bigcup_{a\in [n]}E_a \subseteq U$ of \emph{reported} items with their ownership relations and their weights, and returns a \emph{feasible} set of items.
Feasibility is given by an underlying independence system $(U,\hat{\cF})$ defined on the universe of potential items, whose restriction $(E,\hat{\cF}|_E)$ to the set $E$ is known to the mechanism. 
This is a mild assumption satisfied in many applications since it only requires that the mechanism is able to decide which subset of items reported by the agents is feasible.
The utility of an agent is equal to the total weight of their items in the solution returned by the mechanism.
We are interested in (randomized) mechanisms that are \emph{strategyproof}, in the sense that no agent can increase their (expected) utility by reporting a proper subset of their items.}

Among all strategyproof mechanisms, we are interested in those that provide a good approximation of the optimal weight. 
We call a mechanism $\alpha$-approximate for some $\alpha \geq 1$ if, on any instance, the \changedarx{expected} total weight of the items included in the solution computed by the mechanism is at least the total weight of the items included in an optimal solution divided by $\alpha$.

\subsection{Our Contribution and Techniques}

We provide worst-case approximation guarantees of strategyproof mechanisms without money for the selection of items owned by strategic agents for several independence systems. 
Our results are summarized in \Cref{tab:results}.

{\small
\begin{table}[tb]
\centering
\begin{tabular}{@{}l @{\quad} c @{\quad} c @{\quad} r @{~} l @{\quad} r @{~} l}
\toprule \\[-8pt]
    {\bf setting} & {\bf restriction} & {\bf type} & \multicolumn{2}{c}{\bf upper bound} & \multicolumn{2}{c}{\bf lower bound} \\[3pt] \toprule \\[-7pt]
  \multirow{2}{*}{\shortstack[l]{\nicesy \\ \textit{(e.g., $b$-matching, SBO matroid}\\ \textit{intersection, unit interval scheduling)}}} 
 & & R & 6.018 & \footnotesize{[C.~\ref{cor:nice-systems}]} & $\frac{4\sqrt{2}+2}{7}$ & \footnotesize{\changed{\cite{DG2010truthful}}}\\[6pt]
&   &  &  &   &   &   \\[6pt]
\midrule
multi-demand GAP with $k$~jobs & & R & $\cO(\log k)$ & {\footnotesize[T.~\ref{thm:gap}]} & $\frac{4\sqrt{2}+2}{7}$ & \footnotesize{\changed{\cite{DG2010truthful}}} \\
\midrule

 \multirow{3}{*}{matching, unit weights} & & D & $2$ & \footnotesize{[P.~\ref{prop:greedy-by-agent}]} & $\frac{3}{2}$ & \footnotesize{[P.~\ref{prop:gcardinality-lb}]} \\[3pt]
& & R & $\frac{2n}{n+1}$ & \footnotesize{[T.~\ref{thm:cardinality-matching-rand}]} & $\frac{12}{11}$ & \footnotesize{[P.~\ref{prop:gcardinality-lb}]} \\[3pt]
& $n=2$ & D & $\frac{3}{2}$ & \footnotesize{[T.~\ref{theo:deterministic-cardinality-matching}]} & $\frac{3}{2}$ & \footnotesize{[P.~\ref{prop:gcardinality-lb}]} \\
\bottomrule\\
\end{tabular}
\caption{
\label{tab:results}
Our bounds and previous bounds on the approximation guarantees for deterministic and randomized strategyproof mechanisms in different settings.}
\end{table}}

We begin by developing a simple yet powerful technique to obtain approximation guarantees for mechanisms without money.
Following an approach reminiscent of the celebrated \emph{revelation principle}\changed{~\cite{myerson1981optimal}}, we let our mechanisms internalize the best possible deviations of the agents and compensate them with higher selection probabilities for not deviating.
Call a mechanism \emph{$\beta$-strategyproof} if no agent can benefit by a factor larger than $\beta$ \changed{by hiding items}; then, an $\alpha$-approximate and $\beta$-strategyproof mechanism can be translated into a strategyproof and $\alpha\beta$-approximate one.

This technique allows us to obtain our technically most involved result, a \changed{$6.018$}-approximate strategyproof mechanism for $2$-exchange systems.
These systems are defined via a certain exchange property and encompass, for example, $b$-matchings, strongly base-orderable (SBO) matroid intersection, and unit interval scheduling.
Our mechanism operates by sorting the items according to class--agent pairs, where the class is given by the nearest power of a predefined base below the weight of the items after applying a random shift, and the agents have a fixed order.
It \changed{first} computes a lexicographically optimal feasible set according to this order \changed{and then subsamples the selected items}.
On an intuitive level, \changed{if an agent hides items from a high bucket, then the additional items they may gain in lower buckets can be charged back to the hidden ones.
The subsampling step equalizes the expected contribution of items within the same bucket and removes any advantage from swapping one revealed item for a heavier revealed item from the same bucket.}
The positive results for $b$-matchings improve and generalize previous work of \changed{Chen et al.~\cite{chen2011mechanismdesignmoneystable}}, who gave an \changed{$\cO(\log m)$}-approximation for matching instances with $m$~edges.

We also obtain an $\cO(\log_2 k)$-approximate strategyproof mechanism for multi-demand GAP with $k$ jobs by reducing the problem to a logarithmic number of $b$-matching instances, thus extending prior work beyond the setting in which each agent controls a single job~\cite{DG2010truthful,ChenGL14}.
Our mechanism provides the first nontrivial approximation in this \changed{multi-demand} setting.

\changed{Finally, for cardinality matching (i.e., unit weights), we obtain improved bounds: a deterministic tight $\frac{3}{2}$-approximation for two agents and a randomized $\frac{2n}{n+1}$-approximation for $n$ agents.} 
\changed{For $n=2$, this shows a nontrivial setting where randomization provably helps to obtain better approximation guarantees.}
Both results are proven via charging arguments on the symmetric difference between the optimal set and the output. 

\subsection{Examples}

Our strategyproof mechanism for $2$-exchange systems can model the following applications:
\begin{description}
\item[$b$-matching] Agents propose pairwise projects between two employees, each with an associated profit. Feasibility requires that each employee~$v$ participates in at most $b(v)$ selected projects, yielding a $b$-matching constraint. 
The mechanism aims to select a feasible set of projects maximizing total profit subject to these degree caps.
\item[Intersection of two SBO matroids] A company must select a subset of jobs to run. Each job can run only on a subset of machines (known to the management), so feasible job sets correspond to the independent sets of a transversal matroid, which is strongly base-orderable\changed{~\cite{Brualdi1968}}.
Additionally, employees belong to divisions, and the company enforces per-division limits, which yields a partition matroid constraint.
Hence, feasible job selections are those independent in the intersection of the transversal matroid and the partition matroid, capturing simultaneously (i) existence of a feasible job--machine matching and (ii) division quotas.
\item[Interval scheduling] 
Research proposals request one unit of telescope time (as in Merrifield and Saari~\cite{Merrifield2009}) but specify different feasible time windows.
The mechanism seeks to select a maximum-weight subset of proposals whose requested unit intervals are pairwise disjoint, i.e., an independent set in a unit interval graph.
\end{description}

\subsection{Related Work}
Mechanism design without money is a general topic discussed by \changed{Procaccia and Tennenholtz~\cite{ProcacciaT13}}.
Among the models mentioned in their paper is the model by \changed{Dughmi and Ghosh~\cite{DG2010truthful}}.
In their version of the generalized assignment problem (GAP), every agent corresponds to a single vertex on the left partition of a bipartite graph.
The machines on the right side have capacities, and every edge has a size and a value. Capacities, sizes, and values are common knowledge. 
Every agent may only report a subset of its adjacent edges to the mechanism.
They gave an \changed{$\cO(\log n)$}-approximate strategyproof mechanism. 
They further designed strategyproof mechanisms with better approximations for special cases: a $4$-approximation for the size-invariant GAP where the size of an agent does not depend on the machine it is assigned to, a $4$-approximation for the value-invariant GAP where the value of an agent does not depend on the machine it is assigned to, and a $2$-approximation for the multiknapsack problem where neither the size nor the value of an agent depends on the machine it is assigned to. 
The strategyproof \changed{$\cO(\log n)$}-approximation by \changed{Dughmi and Ghosh~\cite{DG2010truthful}} has been improved to an \changed{$\cO(1)$}-approximation by \changed{Chen et al.~\cite{ChenGL14}}.
\changed{Fadaei and Bichler~\cite{FB2017generalized}} studied a different GAP model where the agents correspond to the machines whose utility is equal to the total value of items assigned to them.
The private information of the agents is the set of items compatible with them. 
They gave a truthful $4$-approximation for this model. 

\changed{Chen et al.~\cite{chen2011mechanismdesignmoneystable}} studied strategyproof mechanisms for the matching problem where the graph is arbitrary and agents own arbitrary subsets of edges.
For the unit-demand setting where at most one edge of each agent can be selected, they gave a $3$-approximation.
For the multi-demand setting, they gave an \changed{$\cO(\log m)$}-approximation where~$m$ is the number of edges.
\changed{We improve this to a $6.018$-approximation in the multi-demand setting.}
For the knapsack problem where agents own items with publicly known sizes and values, they gave a truthful \changed{$\cO(1)$}-approximate mechanism, also for the multi-demand setting.
For the special case of two agents \changed{Feigenbaum and Johnson~\cite{FJ2017selfish}} gave a randomized mechanism with an approximation ratio of $1.522$.
For an arbitrary number of agents, \changed{Cembrano et al.~\cite{CKK2026strategyproof}} gave a deterministic strategyproof $3$-approximation mechanism and a randomized mechanism with an approximation ratio of $2$.

The implications of agents withholding information have been further studied for kidney exchange models.
In these models, the vertices of the graph correspond to patient--donor pairs, and an edge between them indicates a possible cross-donation between the pairs.
The agents correspond to hospitals that each control a subset of the vertices.
The utility of an agent is equal to the number of its own matched pairs, where the matching is determined in two rounds. The first round matching is determined by the mechanism, and in the second, an optimal matching is determined among the hidden and other unmatched vertices.
Strategyproof matching mechanisms incentivize the hospitals to never hide vertices; they have been studied extensively\changed{~\cite{AshlagiFKP15,AshlagiR14,Caragiannis15,Toulis11}}.

 \section{Preliminaries}\label{sec:prelims}

We use $\RR_{+}$ to denote the non-negative reals, \changed{$\ZZ$ for the integers,} and $\NN$ for the \changed{natural numbers}.
For~$n\in \NN$, we let~$[n]\coloneqq\{1,\ldots,n\}$ denote the set of the first $n$ natural numbers. 
An \defi{independence system} is a pair~$(E,\cF)$, where~$E$ is a ground set of items with $|E| = m$ and~$\cF \subseteq 2^E$ is a set system satisfying the following properties: \textit{(i)} $\emptyset\in \cF$; and \textit{(ii)} $S\subseteq T\subseteq E$ and $T\in \cF$ imply $S\in \cF$.
For $E'\subseteq E$, the restriction of $
\cF$ to $E'$ is $\cF|_{E'}\coloneqq \{S\cap E'\mid S\in \cF\}$.
We will refer to the subsets of $E$ that belong to $\cF$ as \defi{independent sets} or \defi{feasible sets}; the remaining subsets of $E$ are called \defi{dependent sets} or \defi{infeasible sets}. 
A set $S \subseteq E$ is called a \defi{base} if it is an inclusion-wise maximal independent set.

Next, we formalize our notion of strategyproof mechanisms for general independence systems and define $2$-exchange systems, a class of independence systems introduced by \changed{Feldman et al.~\cite{MoranFeldman}}.

\subsection{Strategyproof Mechanisms}

\changed{We consider a universe $U$ of potential items to report with an associated independence system $(U,\hat\cF)$.
Each item $e \in U$ has an intrinsic weight $w_e>0$.
The set of items $U_a \subseteq U$ controlled by each agent $a\in [n]$ is private information of agent $a$ (unknown to the mechanism and to other agents).}
We consider items as being unique to their owner; effectively, if two agents possess identical items, they are treated as distinct elements in~$U$.
This ensures that the sets $\{U_a\}_{a \in [n]}$ are disjoint by definition.
Each agent reports a (potentially strict) subset of items $E_a \subseteq U_a$\changed{, and while doing so, they reveal the intrinsic weights of their items $w_e>0$ for $e \in E_a$}.
\changed{We use $E = \bigcup_{a \in [n]} E_a$ to denote the items reported by the agents.}

\changed{A \defi{mechanism} is a (possibly random) function that receives the reported items in $E$ with their ownership relations, the restricted independence family $\cF = \hat \cF|_{E}$, and the weights of items in $E$, and outputs an independent set $S \in \cF$.}
\changed{We allow $w$ to be a weight function on a superset of $E$ and interpret it as the restriction of $w$ on $E$.}
We compress the relevant information available to the mechanism in a tuple $(E,\cF,w)$, where the partition $E = \bigcup_{a \in [n]} E_a$ is implicit. 
We often refer to such a tuple as an \defi{instance} and denote it by $\cI$. 
\changed{Since $\cF$ is uniquely determined by $E$, we often denote the input of a mechanism simply by the pair $(E,w)$.}

We write $S_a \coloneqq S\cap E_a$ for any $S\subseteq E$ and~$a\in [n]$.
When needed, we denote the feasible sets of an instance~$\cI$ by $\cF(\cI)$.
For $S\subseteq \bigcup_{a\in [n]} E_a$, we let $w(S) \coloneqq \sum_{e\in S}w_e$ denote the total weight of $S$ and $w_a(S) \coloneqq \sum_{e \in S_a} w_e$ denote the weight of the items of agent $a$ in set $S$.

\changed{For an instance $(E,\cF,w)$ and an agent $a\in [n]$, a \defi{feasible deviation} of agent $a$ is a reported set $E' \subseteq E$ obtained by hiding only items of agent $a$; equivalently, $E\setminus E' \subseteq E_a$}.
A deterministic mechanism $\rM$ is \defi{strategyproof} on a certain set of instances if, for every instance $(E,\cF,w)$ in this set, every $a\in [n]$, and every \changed{feasible deviation $E'$ of agent $a$}, we have \changed{$w_a(\rM(E,w))\geq w_a(\rM(E',w))$}.
A randomized mechanism $\rM$ is \defi{strategyproof} on a set of instances if, for every instance $(E,\cF,w)$ in this set, every $a\in [n]$, and every \changed{feasible deviation $E'$ of agent $a$}, we have \changed{$\EE[w_a(\rM(E,w))]\geq \EE[w_a(\rM(E',w))]$}. 
We also let~\changed{$\OPT(E,w)\coloneqq \arg\max\{w(S) \mid S\in \cF\}$} denote the optimal feasible set for an instance.\footnote{Here and throughout the paper, we assume a consistent tie-breaking rule.
As a consequence $\max \{w(S) \mid S\in \cF\}$ is achieved by a unique set. 
This can be implemented, e.g., by perturbing weights according to the item labels.}
A mechanism $\rM$ is $\alpha$-approximate on a certain set of instances if, for every instance $(E,\cF,w)$ in this set, it provides an $\alpha$-approximation of the optimal weight (possibly in expectation), i.e., \changed{$\alpha \cdot\EE[w(\rM(E,w))] \geq w(\OPT(E,w))$}.

The following lemma extends that of \changed{Cembrano et al.~\cite[Lemma 2.1]{CKK2026strategyproof}} for the withholding setting under knapsack constraints, and is useful to prove the strategyproofness of our mechanisms.
It states that it suffices to consider agents \changed{hiding} a single item to prove the strategyproofness of a mechanism on a down-closed class of instances, i.e., a class of instances such that removing elements from the ground set keeps the instance within the class.
While we state it for randomized mechanisms, it naturally has the same implication for deterministic mechanisms.
  
\begin{restatable}{lemma}{lemHidingSingle} \label{lem:hiding-single-elements}
    Let $\rM$ be a mechanism that is not strategyproof on a down-closed class of instances.
    Then, there exists an instance $(E,\cF,w)$ in this set, an agent $a \in [n]$, and an item $f \in E_a$ \changed{such that $\EE[w_a(\rM(E,w))] < \EE[w_a(\rM(E\setminus \{f\},w))]$}.
\end{restatable}

\begin{proof}
    Let $\rM$ be a randomized mechanism that is not strategyproof on a set of instances.
    \changed{Then}, there exists an instance $(E,\cF,w)$ in this set, an agent $a \in [n]$, and a \changed{reported set $E' \subseteq E$ with $E\setminus E' \subseteq E_a$} such that \changed{$\EE[w_a(\rM(E,w))] < \EE[w_a(\rM(E',w))]$}.
    Let $q \coloneqq \changed{|E\setminus E'|}$ and let $e_1,\dotsc,e_q$ denote the items in \changed{$E\setminus E'$} in an arbitrary order.
    Let \changed{$E^0 \coloneqq E$} and, for $\ell \in [q]$, let \changed{$E^\ell \coloneqq E \setminus \{e_1,\dotsc,e_\ell\}$}.
    Note that, in particular, \changed{$E^q = E'$}.
    We can now rewrite the inequality
    \[
        \changed{\EE[w_a(\rM(E,w))] - \EE[w_a(\rM(E',w))] < 0}
    \]
    using a telescoping sum to obtain
    \[
        \changed{\EE[w_a(\rM(E,w))] - \EE[w_a(\rM(E',w))] = \sum_{\ell=0}^{q-1} \left(\EE[w_a(\rM(E^\ell,w))] - \EE[w_a(\rM(E^{\ell+1},w))]\right) < 0.}
    \]
    Thus, there exists $\ell \in \{0,\ldots,q-1\}$ such that \changed{$\EE[w_a(\rM(E^\ell,w))] < \EE[w_a(\rM(E^{\ell+1},w))]$}.
    The inequality in the statement of the lemma then holds for the instance \changed{$(E^\ell,\cF|_{E^\ell},w)$} and the item $e_{\ell+1}$.
\end{proof}

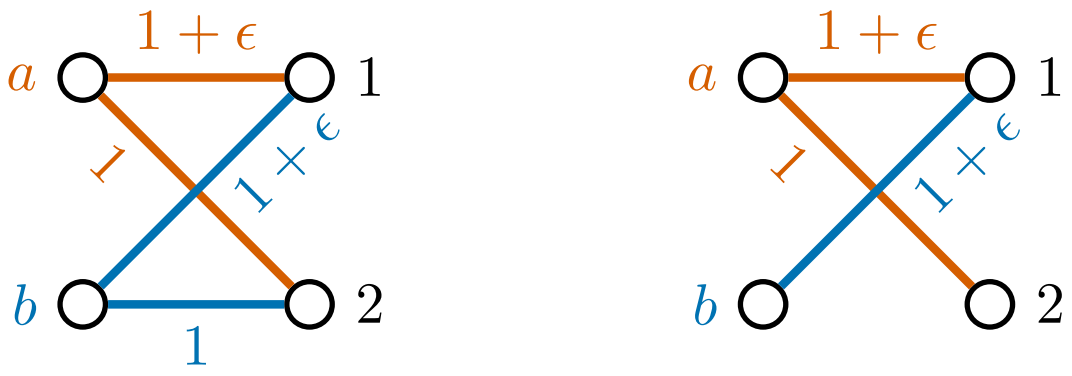
\begin{figure}[tb]
\centering
  \begin{tikzpicture}[scale=1.5]
\node[circle, draw, minimum size=0.3cm, inner sep=0pt, line width=1pt, label=left:\textcolor{myblue}{$b$}] (b) at (0,0) {};
\node[circle, draw, minimum size=0.3cm, inner sep=0pt, line width=1pt,label=left:\textcolor{myred}{$a$}] (a) at (0,1) {};
\node[circle, draw, minimum size=0.3cm, inner sep=0pt, line width=1pt,label=right:$2$] (2) at (1,0) {};
\node[circle, draw, minimum size=0.3cm, inner sep=0pt, line width=1pt,label=right:$1$] (1) at (1,1) {};
\draw[ultra thick,myblue] (b) edge node[below]{$1$} (2);
\draw[ultra thick,myred] (a) edge node[sloped,pos=0.2,below]{$1$} (2); 
\draw[ultra thick,myblue] (b) edge node[sloped,pos=0.5,below right]{$1+\epsilon$} (1);
\draw[ultra thick,myred] (a) edge node[above]{$1+\epsilon$} (1);

\begin{scope}[xshift=3cm]
\node[circle, draw, minimum size=0.3cm, inner sep=0pt, line width=1pt,label=left:\textcolor{myblue}{$b$}] (b) at (0,0) {};
\node[circle, draw, minimum size=0.3cm, inner sep=0pt, line width=1pt,label=left:\textcolor{myred}{$a$}] (a) at (0,1) {};
\node[circle, draw, minimum size=0.3cm, inner sep=0pt, line width=1pt,label=right:$2$] (2) at (1,0) {};
\node[circle, draw, minimum size=0.3cm, inner sep=0pt, line width=1pt,label=right:$1$] (1) at (1,1) {};

\draw[ultra thick,myred] (a) edge node[sloped,pos=0.2,below]{$1$} (2); 
\draw[ultra thick,myblue] (b) edge node[sloped,pos=0.5,below right]{$1+\epsilon$} (1);
\draw[ultra thick,myred] (a) edge node[above]{$1+\epsilon$} (1); 
\end{scope}

\end{tikzpicture}
 \caption{
\label{fig:lower}
Example implying a lower bound of $2$ on the approximation of the social welfare of deterministic strategyproof mechanisms. In each graph, the vertices on the left are the agents and the vertices on the right are the machines. All sizes and capacities are $1$; the weights of the edges are written next to them.
}
\end{figure}

To illustrate the intrinsic challenges of designing strategyproof mechanisms, we recall in Figure~\ref{fig:lower} the example given by \changed{Dughmi and Ghosh~\cite[Theorem~3.3]{DG2010truthful}} in the context of GAP, \changed{where a mechanism has to assign agents (vertices on the left) to machines (vertices on the right).}
\changedarx{Fix any $\alpha\in [1,2)$ and $\varepsilon>0$ sufficiently small that $\frac{2+\varepsilon}{1+\varepsilon} > \alpha$.} 
In the graph on the left, a mechanism needs to assign agents~$a$ and~$b$ to a machine each to be \changedarx{$\alpha$-approximate}. As the situation is symmetric, it is without loss of generality to assume that agent~$a$ is assigned to~$1$ and agent~$b$ is assigned to~$2$. 
In the graph on the right, agent~$b$ hides edge $\{b,2\}$.
Due to strategyproofness, in this graph agent~$b$ cannot be assigned to $1$, so no deterministic strategyproof mechanism can be \changedarx{$\alpha$-approximate.
This implies a lower bound of $2$ on the approximation of the social welfare of deterministic strategyproof mechanisms.}

\subsection{\texorpdfstring{$2$}{2}-Exchange Systems}

An independence system $(E,\cF)$ is a \defi{\nicesy} if for every pair of independent sets $I,I'\in \cF$ there is a bipartite graph $\cG(I,I')$ called the \defi{exchange graph} with the following properties:
\begin{enumerate}
    \item[\it(i)] The two partition classes of vertices are $I \setminus I'$ and $I' \setminus I$;
    \item[\it(ii)] for every $S \subseteq I'\setminus I$, we have that $I \cup S \setminus N(S) \in \cF$; \label{item:nice-ii}
    \item[\it(iii)] the maximum degree of $\cG(I,I')$ is at most 2;
\end{enumerate}
where $N(S)$ denotes the set of neighbors of vertices in $S$.

While the definition of \nicesys may look technical, it is satisfied by natural systems such as $b$-matchings, intersections of two strongly base-orderable matroids, and unit interval scheduling; see \Cref{sec:applications-nice-systems} for more details.
We refer to instances of the form $(E,\cF,w)$, where $(E,\cF)$ is a \nicesy, as \defi{\nice instances}.

We will make extensive use of the fact that the definition of \nicesys can be made two-sided.

\begin{restatable}{lemma}{lemTwoSidedExchange}\label{lem:two-sided-exchange}
    Let $(E,\cF)$ be a $2$-exchange system.
    Then, for every $I,I'\in \cF$, the exchange graph $\cG(I,I')$ is such that, for every $S\subseteq I\setminus I'$, we have that $I'\cup S\setminus N(S) \in \cF$.
\end{restatable}

\begin{proof}
    Let $\cG(I,I')$ be the exchange graph given by the 2-exchange system, $S\subseteq I\setminus I'$, and define $A = (I'\setminus I)\setminus N(S)$.
    By \ref{item:nice-ii}, we obtain that
    \[
    I \cup A \setminus N(A) = (I\cap I') \cup [(I\setminus I') \setminus N(A)] \cup A \in \cF.
    \]
    Since $S \subseteq (I\setminus I') \setminus N(A)$ we conclude that $(I \cap I') \cup A \cup S \in \cF$.
    Recalling that $A = (I'\setminus I)\setminus N(S)$, we obtain that $I' \setminus N(S) \cup S \in \cF$, as desired.
\end{proof}

\changed{
We also use the following approximation guarantee of $\Greedy$ on $2$-exchange systems, as noted by Feldman et al.~\cite{MoranFeldman}}.
Here, $\Greedy$ starts with the empty set and the items in non-increasing order by weight, and iteratively adds the item to the current set if it maintains feasibility.

\begin{lemma} \label{lem:nice-systems-2-cb}
    Let $(E,\cF,w)$ be a \nice instance and let $G$ be the output of $\Greedy$. 
    Then $w(G)\geq \frac{1}{2} \changed{w(\OPT(E,w))}$, independently of the non-increasing order used by $\Greedy$.
\end{lemma} 

\section{\changedarx{Strategyproof Mechanisms for 2-Exchange Systems and GAP}}

\subsection{From Approximate Strategyproofness to Strategyproofness}
\label{sec:reduction}

In this section, we introduce and apply a reduction technique from approximate strategyproofness to strategyproofness.
In a nutshell, the idea is to internalize in the mechanism the agents' best possible deviations.
We show that, if these deviations allow agents to improve their weight by a factor of at most~$\beta$ in the original mechanism, scaling down the selection probabilities by at most~$\beta$ suffices to incentivize truthful reporting.
Thus, we effectively translate an approximately strategyproof mechanism into a strategyproof one, at the cost of an additional loss in the approximation factor.

Formally, call a mechanism \defi{$\beta$-strategyproof} on a certain set of instances, for $\beta\geq 1$, if for every instance $(E,\cF,w)$ in this set, every agent $a\in [n]$, and every \changed{feasible deviation $E'$ of agent $a$}, the inequality \changed{$\beta \cdot \EE[w_a(\rM(E,w))] \geq \EE[w_a(\rM(E',w))]$} holds.
The following lemma formalizes our reduction.

\begin{restatable}{lemma}{lemSPToApp} \label{lem:sp-to-app}
    If there is a mechanism $\rM$ that is $\alpha$-approximate and $\beta$-strategyproof on a \changedarx{down-closed class} of instances, then there is a mechanism $\rM'$ that is strategyproof and $\alpha \beta$-approximate on this \changedarx{class} of instances.
\end{restatable}

\begin{proof}
    \changednew{
    Let $\rM$ be as in the statement and let $(E,\cF,w)$ be an arbitrary instance of the considered \changedarx{class}.
    We first describe $\rM'$ as a probability distribution over the elements.
    For every $a \in [n]$ and $e \in E_a$, if $ \PP[e \in \rM(E,w)] = 0 $ we fix $ \PP[e \in \rM'(E,w)] = 0 $, and if $ \PP[e \in \rM(E,w)] > 0 $ we fix
    \begin{equation*}
        \PP[e \in \rM'(E,w)] = \frac{\max\{\EE[w_a(\rM(E^*,w))] \mid E^* \subseteq E \text{ and } E\setminus E^* \subseteq E_a\}}{\beta\cdot \EE[w_a(\rM(E,w))]} \cdot \PP[e \in \rM(E,w)].
    \end{equation*}
    The latter is well defined, since $\PP[e \in \rM(E,w)] > 0$ with $w_e>0$ implies $\EE[w_a(\rM(E,w))]>0$.
    Note that we have for every $e \in E$ that $\PP[e \in \rM'(E,w)] \leq \PP[e \in \rM(E,w)]$, since $\rM$ is $\beta$-strategyproof. 
    We use this fact to prove that $\rM'$ corresponds to a distribution over independent sets.
    \begin{restatable}{claim}{reductionrealizable}
        \label{claim:reduction-realizable}
        $\rM'$ can be realized as a distribution over independent sets.
    \end{restatable}

    \begin{proof}
    \renewcommand{\qedsymbol}{$\blacksquare$}
    Recall that $\M$ is a distribution over independent sets and let $\lambda_I = \PP[I = \M(E,w)]$ for every $I\in \cF$.
    Further, we define $p_e = \sum_{I \in \cF : e \in I} \lambda_I = \changednew{\PP[e \in \M(E,w)]}$.
    We prove the following stronger statement:
    Every $q \in [0,1]^E$ such that $q\leq p$ is realizable as a distribution over independent sets.

    We begin by considering the case when $q$ and $p$ differ in exactly one coordinate $k\in E$.
    This implies that $0\leq q_k<p_k$.
    We now consider the following random variable $D$ over $\cF$
    \[
    \PP[D = I] = \begin{cases}
        \lambda_I & \text{if $k \notin I$ and $I\cup\{k\}\notin \cF$}, \\
        \lambda_I+\left(1-\frac{q_k}{p_k}\right)\lambda_{I\cup\{k\}} & \text{if $k \notin I$ and $I\cup\{k\}\in \cF$}, \\
        \lambda_I\frac{q_k}{p_k} & \text{if $k \in I$.}
    \end{cases}
    \]
    We now check that $D$ induces a distribution over independent sets.
    Indeed,
    \begin{align*}
        &\sum_{I \in \cF} \PP[D=I] \\
        &= \sum_{I \in \cF : k\notin I , I\cup\{k\} \notin \cF} \lambda_I + \sum_{I \in \cF : k\notin I , I\cup\{k\} \in \cF} \left(\lambda_I + \left(1-\frac{q_k}{p_k}\right)\lambda_{I\cup\{k\}}\right) + \sum_{I\in\cF : k\in I} \lambda_I \frac{q_k}{p_k} \\
        &= \sum_{I \in \cF : k\notin I} \lambda_I + \sum_{I \in \cF : k\in I} \left(\left(1-\frac{q_k}{p_k}\right)\lambda_I + \frac{q_k}{p_k} \lambda_I\right) \\
        &= \sum_{I\in\cF} \lambda_I = 1,
    \end{align*}
    where in the second equality we used the fact that $(E,\cF)$ is downward closed.

    We continue by checking that the marginals of $D$ match the vector $q$.
    For items $e\neq k$, we perform a similar computation as before
    \begin{align*}
        \PP[e \in D] &= \sum_{I \in \cF : e\in I,k\notin I , I\cup\{k\} \notin \cF} \lambda_I + \sum_{I \in \cF : e\in I, k\notin I , I\cup\{k\} \in \cF} \left(\lambda_I + \left(1-\frac{q_k}{p_k}\right)\lambda_{I\cup\{k\}} \right) \\
        & \quad + \sum_{I\in\cF : e,k\in I} \lambda_I \frac{q_k}{p_k} \\
        &= \sum_{I \in \cF : e\in I, k\notin I} \lambda_I + \sum_{I \in \cF : e,k\in I} \left(\left(1-\frac{q_k}{p_k}\right)\lambda_I + \frac{q_k}{p_k} \lambda_I\right) \\
        &= \sum_{I\in \cF : e \in I} \lambda_I = p_e = q_e.
    \end{align*}
    For element $k$, we note that
    \[
    \PP[k \in D] = \sum_{I \in \cF : k \in I} \PP[D=I] = \frac{q_k}{p_k} \sum_{I\in \cF : k \in I}\lambda_I = \frac{q_k}{p_k}p_k = q_k.
    \]

    We conclude the proof by noting that if the vector $q$ differs from $p$ in $\ell$ coordinates, we can repeat the aforementioned construction $\ell$ times.
\end{proof}

    The approximation factor of $\rM'$ holds because $\rM$ is assumed to be $\alpha$-approximate, and since we have for every $e \in E$ that $\beta \cdot \PP[e \in \rM'(E,w)] \geq \PP[e \in \rM(E,w)]$.
    Finally, to see that $\rM'$ is strategyproof, consider an agent $a\in [n]$ and a feasible deviation $E'$ of agent $a$.
    The case where $\EE[w_a(\rM(E',w))]=0$ is clear, and if $\EE[w_a(\rM(E',w))] > 0$, we have that
    \begin{align*}
        &\EE[w_a(\rM'(E',w))] \\
        &=\sum_{e\in E'_a} \frac{\max\{\EE[w_a(\rM(E^*,w))] \mid E^* \subseteq E' \text{ and } E'\setminus E^* \subseteq E'_a\}}{\beta\cdot \EE[w_a(\rM(E',w))]} \cdot \PP[e \in \rM(E',w)] \cdot w_e \\
        &=\frac{1}{\beta} \max\{\EE[w_a(\rM(E^*,w))] \mid E^* \subseteq E' \text{ and } E'\setminus E^* \subseteq E'_a\},
    \end{align*}
    which is maximized by reporting all items $E_a$.
    }
\end{proof}

\subsection{The Bucket-Quota Mechanism and Lexicographic Optimization}

We introduce a natural mechanism that we will show to be approximately strategyproof and approximately optimal on \changed{$2$-exchange} systems, allowing us to apply our reduction from \Cref{lem:sp-to-app}.
\changed{The mechanism groups items into class--agent buckets according to rounded weights after a random shift, computes a lex-optimal feasible set with respect to these buckets, and then subsamples within each bucket.}

We introduce some notation to define the mechanism formally.
Given $b>1$ and an instance~$(E,\cF,w)$, we define the \defi{class--agent buckets} for a shift $x\in [0,1]$ as follows:
\[
    B_{i,a}(x) = \bigl\{e \in E_a \;\big\vert\; w_e \in [b^{x+i},b^{x+i+1}) \bigr\} \quad \text{for every } a\in [n],\ i\in \ZZ.
\]
Whenever $x$ is fixed, we omit it from this notation.

We now define various orders over class--agent pairs and items.
For class--agent pairs $(i,a)$ and~$(j,c)$, we write~$(i,a) \prec (j,c)$ if either~$i<j$ or~$i=j$ and $a<c$.
As usual, we use the notation~$(i,a)\preceq (j,c)$ to mean that either $(i,a) \prec (j,c)$ or $(i,a) = (j,c)$.
Naturally, this induces an order over items given by the ordering of their buckets; i.e., for $x\in [0,1]$ and $e,f\in E$, we say that~$e \prec f$ if there are two class--agent pairs~$(i,a)$ and~$(j,c)$ such that~$e \in B_{i,a}(x)$ and $f \in B_{j,c}(x)$ with $(i,a) \prec (j,c)$.

We now extend this order to sets of items.
For a fixed $x\in [0,1]$, we say that a set $S \subseteq E$ is \defi{(class--agent) lex-larger} than $S'\subseteq E$ for the given instance if there is a class--agent pair~$(i,a)$ such that~$|S \cap B_{i,a}(x)| > |S' \cap B_{i,a}(x)|$ and for all~$(j,c)$ with~$(j,c) \succ (i,a)$ we have~$|S \cap B_{j,c}(x)| = |S' \cap B_{j,c}(x)|$.
Similarly, we say that two sets $S,S'\subseteq E$ are \defi{(class--agent) lex-equal} if for all class--agent pairs $(i,a)$, we have $|S \cap B_{i,a}(x)| = |S' \cap B_{i,a}(x)|$.
We overload the $\prec$ notation and use it also for sets; i.e., for sets $S,S'\subseteq E$, we use the notations $S'\prec S$, $S' \preceq S$ and $S' \sim S$ to mean that $S$ is lex-larger than $S'$, lex-larger or lex-equal to $S'$, and lex-equal to $S'$, respectively.

\changed{Now we are ready to define the $\bucketquota$ mechanism, which is formally described in \Cref{alg:bucket-quota}.
The mechanism first chooses a random shift $x$ and computes a lex-optimal independent set $M^*$ according to the class--agent buckets defined by $x$.}
\changed{Then, for each item in $M^*$, it assigns a selection probability that is proportional to the lower endpoint of the weight interval of its bucket and inversely proportional to its weight, and adds it to the output with this probability, \changedarx{independently of other items.}}
\changed{Note that the lex-optimal independent set can be reduced to a standard maximum-weight optimization by assigning exponentially separated surrogate weights to the buckets, so it is tractable whenever the underlying optimization problem is tractable.}

\subsection{A Strategyproof Mechanism for \texorpdfstring{$2$}{2}-Exchange Systems}

In this section, we analyze $\bucketquota$ and show that it is approximately strategyproof and approximately optimal on \nice instances.
Using \Cref{lem:sp-to-app}, this yields a mechanism that is strategyproof and approximately optimal.

\begin{algorithm}[t]
\caption{$\bucketquota$ with base $b>1$}
  \label{alg:bucket-quota}
\begin{algorithmic}
    \Require An instance $(E,\cF,w)$.
    \Ensure A set $M \in \cF$.
    \State Choose $x \in [0,1]$ uniformly at random.
    \State $M^* \gets$ a lex-optimal independent set for the class--agent buckets $\{B_{i,a}(x)\}_{i\in \ZZ,a\in [n]}$.
    \State \changed{$M \gets \emptyset$.}
    \For{$e \in M^*$}
        \State \changed{$p_e \gets b^{x+i}/w_e$, where $(i,a)$ is such that $e \in B_{i,a}(x)$.}
        \State \changed{Add $e$ to $M$ with probability $p_e$.}
    \EndFor
    \State \textbf{return} \changed{$M$}
\end{algorithmic}
\end{algorithm}

The next lemma states the approximate \changed{strategyproofness of $\bucketquota$ on} \nice instances.

  \begin{lemma}
     \label{lem:bucket-quota-strategyproof}
    For $b>1$, $\bucketquota$ with base~$b$ is \changed{$\frac{b+1}{b-1}$}-strategyproof on \nice instances.
  \end{lemma}
 
To prove this lemma, we \changed{compare the lex-optimal candidate sets obtained from the truthful report and from a report where a single agent hides items.}
\changed{First, we note that the subsampling makes every item in the same bucket contribute the same expected weight, essentially reducing to the cardinality case.}
\changed{We then consider a charging argument.}
\changed{Here, we restrict to one} connected component of the exchange graph\changed{, and show that any extra item gained by the} agent in a bucket $B_{i,a}$ \changed{can be charged to a hidden item of that agent in a higher bucket.}
\changed{Then, we use properties of the exchange graph to show that every hidden item gets charged not too often, which} ultimately allows us to bound the \changed{improvement of the agent}.

\begin{proof}[Proof of \Cref{lem:bucket-quota-strategyproof}]
    We consider an instance $(E,\cF,w)$, where $(E,\cF)$ is a \nicesy.
    We fix a realization of $x \in [0,1]$ for the whole proof; we thus omit this argument from the class--agent buckets notation.
    Let $a\in [n]$ and \changed{let $E'\subseteq E$ be such that $E\setminus E' \subseteq E_a$, that is, only items of agent $a$ may be hidden}.
    We abbreviate the outcome of $\bucketquota$ for $(E,w)$ and \changed{$(E',w)$} by $\ALG(E,w)$ and \changed{$\ALG(E',w)$}, respectively.

    We consider the class--agent buckets $\{B_{i,c}\}_{i \in \ZZ, c \in [n]}$ and $\{B'_{i,c}\}_{i \in \ZZ, c \in [n]}$ corresponding to the \changed{reported sets $E$ and $E'$}, respectively.
    Let $I\in \cF$ be a lex-optimal independent set for the class--agent buckets $\{B_{i,c}\}_{i \in \ZZ, c \in [n]}$, and let \changed{$I' \in \cF|_{E'}$ be a lex-optimal independent} set for the class--agent buckets $\{ B'_{i,c}\}_{i \in \ZZ, c \in [n]}$.
    We differentiate between the orders induced by the class--agent buckets $\{B_{i,c}\}_{i \in \ZZ, c \in [n]}$ and $\{B'_{i,c}\}_{i \in \ZZ, c \in [n]}$, denoting them by $\prec$ and $\prec'$, respectively.
    Let $S$ be the set of items in $I$ that agent $a$ \changed{hides}, i.e., \changed{$S\coloneqq I \cap (E_a \setminus E')$}.

    We now consider $\cG=\cG(I,I')$, the bipartite graph given by the definition of a \nicesy for $I,I' \in \cF$. 
    As in that definition, for a set $T\subseteq I\Delta I'$ we denote its set of neighbors in this graph by~$N(T)$.
    For~$T\subseteq I\Delta I'$ and $i\in \ZZ$, we define~$d_i(T)$ as the number of elements gained by agent~$a$ in the bucket~$B_{i,a}$ restricted to $T$; i.e.,
    $d_i(T) \coloneqq |T \cap I' \cap B_{i,a}| - |T \cap I \cap B_{i,a}|$.
    We claim the following.
    \begin{restatable}{claim}{beautifulclaim}
        \label{claim:bucket-diff}
        For every connected component of $\cG$, with vertex set $F$, and every $i \in \ZZ$, we have that 
        \(\sum_{j>i}|F\cap S \cap B_{j,a}| \geq \frac{d_i(F)}{2}\).
    \end{restatable}

    Before proving the claim, we show how it allows us to conclude the lemma.
    Let $p_e$ be as in \Cref{alg:bucket-quota}.
    Then, we have
    \begin{align*}
        \EE[w_a(\ALG(E',w))] - \EE[w_a(\ALG(E,w))]
        &= \changed{\sum_{e \in I' \cap E'_a} p_e w_e - \sum_{e \in I \cap E_a} p_e w_e} \\
        &= \changed{\sum_{i \in \ZZ} (|I' \cap B_{i,a}| - |I \cap B_{i,a}|) b^{x+i}} \\
        &= \sum_{i \in \ZZ} \sum_F d_i(F)\changed{b^{x+i}},
    \end{align*}
    where the sum over $F$ is over the vertex sets of connected components of $\cG$.
    Using \Cref{claim:bucket-diff} we obtain
    \begin{align*}
        \sum_{i \in \ZZ} \sum_F d_i(F)\changed{b^{x+i}}
        &\leq 2 \sum_{i \in \ZZ} \sum_F \sum_{j>i} |F \cap S \cap B_{j,a}| \changed{b^{x+i}} \\
        &= 2\sum_{i \in \ZZ} \sum_{j>i} |B_{j,a} \cap S| \changed{b^{x+i}},
    \end{align*}
    where the last equality uses that the sets $F$ partition the vertex set.
    Exchanging sums, we obtain that
    \begin{align*}
        2\sum_{i \in \ZZ} \sum_{j>i} |B_{j,a} \cap S| \changed{b^{x+i}}
        &= 2\sum_{j \in \ZZ} |B_{j,a} \cap S| \sum_{i<j} \changed{b^{x+i}} \\
        &= \changed{\frac{2}{b-1}} \sum_{j \in \ZZ} |B_{j,a} \cap S| b^{x+j} \\
        &= \changed{\frac{2}{b-1}} \sum_{e \in S} p_e w_e \\
        &\leq \changed{\frac{2}{b-1}}\EE[w_a(\ALG(E,w))],
    \end{align*}
    from which we conclude that \changed{$\EE[w_a(\ALG(E',w))] \leq \frac{b+1}{b-1}\EE[w_a(\ALG(E,w))]$}.

    We now prove \Cref{claim:bucket-diff}.
    
    Given $F$ and $i\in \ZZ$ as in the statement, we say that a set of paths $\cP=\{P_1,\dots, P_{d_i(F)}\}$ in $F$ is an $i$-covering of $F$ if 
    \begin{enumerate}
        \item[\it(i)] each item in $F$ belongs to at most two paths in $\cP$;\label{item:cov1}
        \item[\it(ii)] the neighbors of the endpoints of each path $P_{\ell}$ that are not in $P_\ell$ lie in $I'\cap B_{i,a}$, i.e., $N(P_\ell)\setminus P_\ell \subseteq I'\cap B_{i,a}$ for $\ell\in [d_i(F)]$;\label{item:cov2}
        \item[\it(iii)] $d_i(P_\ell) = 1$ for each $\ell \in [d_i(F)]$.\label{item:cov3}
    \end{enumerate}

    \begin{restatable}{claim}{claimPathDec}\label{claim:path-decomposition}
       If $d_i(F) > 0$, there exists an $i$-covering of $F$.
    \end{restatable}

\begin{proof}
\renewcommand{\qedsymbol}{$\blacksquare$}
Let $F$ be the vertex set of a connected component of $\cG$ such that $d\coloneq d_i(F)\geq 1$.
If $d_i(F)=1$, it is clear that a spanning path of $F$ satisfies the claim.
\changedarx{Hence, we assume $d_i(F)\geq 2$ in what follows.}

First, we consider the case when $F$ is a path, say, $x_1,\dots,x_{|F|}$.
For $\ell \in [d]$, we define $t_\ell$ as the smallest index $k$ such that $d_i(\{x_1,\dots, x_k\}) = \ell$ and
note that $x_{t_\ell} \in I' \cap B_{i,a}$.
Furthermore, for convenience, we define $t_0=0$ and $t_{d+1}=|F|+1$.
For $\ell \in [d]$, we now define the paths:
\[
P_{\ell} \coloneqq x_{t_{\ell-1}+1},\dots,x_{t_{\ell+1}-1}
\]
It is clear that \emph{(i)} and \emph{(ii)} hold.
To see that \emph{(iii)} holds, note that
\[
d_i(P_{\ell})=d_i(\{x_1,\dots,x_{t_{\ell+1}-1}\})-d_i(\{x_1,\dots,x_{t_{\ell-1}}\}) = \ell - (\ell-1) = 1.
\]

We now consider the case when $F$ is a cycle.
We label the vertices cyclically $x_1,\dots, x_{|F|}$ and consider their indices also cyclically; i.e., modulo $|F|$.
As before, for $\ell \in [d]$, we define $t_\ell$ as the smallest index $k$ such that $d_i(\{x_1,\dots,x_k\})=\ell$.
Further, we now define $t_0 = t_d - |F|$ and $t_{d+1} = t_1 + |F|$.
For $\ell \in [d]$, as before, we now define the paths:
\[
P_{\ell} \coloneqq x_{t_{\ell-1}+1},\dots,x_{t_{\ell+1}-1}
\]
Again, it is clear that \emph{(i)} holds.
For \emph{(ii)}, we note that \changedarx{$x_{t_\ell} \in I'\cap B_{i,a}$} for every $\ell \in \{0,\dots, d+1\}$.
To see that $\emph{(iii)}$ holds, we see that
\[
d_i(P_\ell) = d_i(\{x_{t_{0}},\dots, x_{t_{\ell+1}-1}\})-d_i(\{x_{t_{0}},\dots, x_{t_{\ell-1}}\})= \ell - (\ell-1) = 1
\]
for every $\ell\in [d-1]$, and
\begin{align*}
    d_i(P_d) & = d_i(\{x_{t_{d-1}+1},\dots,x_{t_1-1}\}) = d_i(F) - d_i(\{x_{t_1},\dots,x_{t_{d-1}}\})\\
    & = d - (d_i(\{x_{t_0},\dots,x_{t_{d-1}}\}) - d_i(\{x_{t_0},\dots,x_{t_1-1}\})) = d-(d-1) = 1.
\end{align*}
Thus, in both cases, taking $\cP=\{P_1,\dots, P_d\}$ satisfies the claim.
\end{proof}

We now use \Cref{claim:path-decomposition} to conclude \Cref{claim:bucket-diff}.
     
    If $d_i(F)\leq 0$ the claim follows trivially, so we assume that $d_i(F) > 0$ in what follows.
     Let $\cP=\{P_1,\dots, P_{d_i(F)}\}$ be an $i$-covering of $F$.
    We fix $\ell\in [d_i(F)]$ and denote $P=P_\ell$.

    We aim to charge the items gained in the path $P$ to an item in $P$ that agent $a$ \changed{hides and loses from} a higher bucket, i.e., an item in $P\cap S \cap B_{j,a}$ for some $j>i$.
    To this end, we suppose for the sake of contradiction that there is no such item; i.e.,
\begin{equation}
\label{eq:contradiction-supposition}
P\cap S \cap B_{j,a}=\emptyset \text{ for every } j>i.
\end{equation}
 
\changed{We begin with the following observation: There exists $(i^*,a^*)\succ (i,a)$ such that
    \begin{equation}
        |P\cap I\cap B_{i^*,a^*}|>|P\cap I' \cap B_{i^*,a^*}| \text{ and } |P\cap I\cap B_{j,c}|=|P\cap I' \cap B_{j,c}|  \text{ for every } (j,c)\succ (i^*,a^*).\label{prop:lex-dominance}
    \end{equation}
    Otherwise, property \textit{(ii)} in the definition of $i$-covering would yield $I\prec I\Delta P$, and
    \[
    I\Delta P = (I \cup (P\cap I')) \setminus (P \cap I) = (I \cup (P \cap I')) \setminus N(P\cap I') \in \cF,
    \]
    since $P\cap I = N(P\cap I')$ \changedarx{from the fact that $P$ is an alternating path and} from property \textit{(ii)} in the definition of $i$-covering.
    Hence, this contradicts the lex-optimality of $I$.

    We now claim that
    \begin{equation}
        \label{eq:bucket-equality}
        P\cap B_{j,c}=P\cap B'_{j,c} \text{ for every } (j,c)\succ (i,a).
    \end{equation}
    Indeed, if $c\neq a$, then agent $a$ is the only one who can hide items, so $B_{j,c}=B'_{j,c}$.
    If $c=a$ and $(j,a)\succ (i,a)$, then necessarily $j>i$, and \eqref{eq:contradiction-supposition} implies that $P$ contains no hidden item of agent $a$ in bucket $B_{j,a}$.

    We use \eqref{prop:lex-dominance} and \eqref{eq:bucket-equality} to conclude that
    \begin{align*}
        |P\cap I\cap B'_{i^*,a^*}|& \stackrel{\text{\eqref{eq:bucket-equality}}}{=}|P\cap I\cap B_{i^*,a^*}|\stackrel{\text{\eqref{prop:lex-dominance}}}{>}|P\cap I' \cap B_{i^*,a^*}|\stackrel{\text{\eqref{eq:bucket-equality}}}{=}|P\cap I' \cap B'_{i^*,a^*}|, \\
        \intertext{and for every $(j,c)\succ (i^*,a^*)$ that}
        |P\cap I\cap B'_{j,c}|& \stackrel{\text{\eqref{eq:bucket-equality}}}{=}|P\cap I\cap B_{j,c}|\stackrel{\text{\eqref{prop:lex-dominance}}}{=}|P\cap I' \cap B_{j,c}|\stackrel{\text{\eqref{eq:bucket-equality}}}{=}|P\cap I' \cap B'_{j,c}|.
    \end{align*}
    But then, \changedarx{$I'\prec' ((I'\cup (P\cap I))\setminus N(P \cap I))\cap E'$} as the neighbors of the endpoints of $P$ that are not in $P$ are contained in $B_{i,a}$ from property \textit{(ii)} in the definition of $i$-covering. 
    Since \changedarx{$((I'\cup (P\cap I))\setminus N(P \cap I))\cap E' \in \cF|_{E'}$},
    this contradicts the lex-optimality of $I'$ with respect to the order $\prec'$.}

    We conclude that $P\cap S \cap B_{j,a}\neq \emptyset$ for some $j>i$.
    Thus, for each $\ell\in [d_i(F)]$ we can charge the path $P_\ell$ to the corresponding item.
    Since each item belongs to at most two paths due to property \textit{(i)} in the definition of $i$-covering, we conclude that 
    \[
    \sum_{j>i}|F\cap S \cap B_{j,a}| \geq \frac{1}{2} \sum_{j>i} \sum_{\ell\in [d_i(F)]} |P_\ell \cap S \cap B_{j,a}|\geq \frac{d_i(F)}{2}.\qedhere
    \]
\end{proof}

 \changed{The same mechanism also preserves, up to the expected loss from bucketing ($\int_{0}^1 b^{-x}dx=\frac{b-1}{b\ln b}$), the constant-factor approximation guarantee of $\Greedy$} on $2$-exchange systems. This analysis is inspired by the work of Matuschke et al.~\cite{matuschke2018robust}.

  \begin{restatable}{lemma}{lemBucketQuotaApp}
     \label{lem:bucketquota-approximation}
    For $b>1$, $\bucketquota$ with base $b$ is $\frac{2b\ln b}{b-1}$-approximate on \nice instances.
  \end{restatable}

\begin{proof}
    We fix $b>1$ and consider a \nice instance $\cI = (E,\cF,w)$.
    \changed{For a fixed realization of $x\in [0,1]$, let $I_x$ be the lex-optimal independent set for the class--agent buckets $\{B_{i,a}(x)\}_{i\in \ZZ,a\in [n]}$, and let $\ALG_x(E,w)$ denote the random output of \bucketquota\ conditioned on this value of~$x$.}
    Let $\OPT(E,w)$ be the optimal solution. 
    \changed{We define surrogate weights $\tilde w^x \in \RR^E_+$ by}
    \[
        \changed{\tilde w^x_e \coloneqq b^{x+\lfloor \log_b w_e -x \rfloor}
        \qquad\text{for every } e\in E.}
    \]
    \changed{If $e \in B_{i,a}(x)$, then $\tilde w^x_e=b^{x+i}$ and the subsampling step of \Cref{alg:bucket-quota} keeps $e$ with probability $\tilde w^x_e/w_e$.}
    \changed{Hence, conditioning on $x$, the expected contribution of each item $e \in I_x$ is exactly $\tilde w^x_e$, and therefore}
    \begin{equation}
        \label{eq:bucketquota-approximation-1}
        \changed{\EE[w(\ALG_x(E,w))] = \sum_{e \in I_x}\tilde w^x_e = \tilde w^x(I_x).}
    \end{equation}

    We now consider an ordering $e_1,\dots,e_m$ of the items in $E$ such that
    \begin{enumerate}
        \item all items of the same bucket appear consecutively,
        \item \changed{in each bucket $(i,a)$, the items of $B_{i,a}(x)\cap I_x$ appear before the items of $B_{i,a}(x) \setminus I_x$,}
        \item \changed{if $(i,a) \succ (j,c)$, then all items of $B_{i,a}(x)$ appear before items of $B_{j,c}(x)$.}
    \end{enumerate}
    \changed{Running the standard greedy algorithm in this order with weights $\tilde w^x$ returns $I_x$, \changedarx{since accepting any item outside this set would yield a lex-larger feasible set.}}
    Thus, by \Cref{lem:nice-systems-2-cb}, we obtain
    \allowdisplaybreaks
    \begin{align}
        \changed{\tilde w^x(I_x)} &\changed{\geq \frac{1}{2}\tilde w^x(\OPT(E,\tilde w^x)) \nonumber}\\
        &\changed{\geq \frac{1}{2}\tilde w^x(\OPT(E,w)) \nonumber}\\
        &\changed{= \frac{1}{2}\sum_{e \in \OPT(E,w)} b^{x+\lfloor \log_b w_e -x \rfloor} \nonumber}\\
        &\changed{= \frac{1}{2}\sum_{e \in \OPT(E,w)} w_e\, b^{\lfloor \log_b w_e -x \rfloor - (\log_b w_e-x)}.}
        \label{eq:bucketquota-approximation-2}
    \end{align}

    \changed{Combining \eqref{eq:bucketquota-approximation-1} and \eqref{eq:bucketquota-approximation-2} and averaging over $x\in [0,1]$, we obtain}
    \begin{align*}
        \changed{\EE[w(\bucketquota(E,w))]} &\changed{\geq \frac{1}{2}\sum_{e \in \OPT(E,w)} w_e \, \EE\left[b^{\lfloor \log_b w_e -x \rfloor - (\log_b w_e-x)}\right] }\\
        &\changed{= \frac{1}{2} w(\OPT(E,w)) \int_0^1 b^{-t}\, \mathrm{d}t }\\
        &\changed{= \frac{b-1}{2b\ln b}\, w(\OPT(E,w)),}
    \end{align*}
    \changed{where the first equality uses that, for every fixed $e$, the random variable $\lfloor \log_b w_e -x \rfloor - (\log_b w_e-x)$ is uniformly distributed on $(-1,0]$ when $x$ is uniform on $[0,1]$.}
\end{proof}

Combining \Cref{lem:sp-to-app,lem:bucket-quota-strategyproof,lem:bucketquota-approximation}, we directly obtain the main result of this section.
\begin{theorem}
    \label{thm:nice-systems}
    For every $b>1$, there is a mechanism that is strategyproof and \changed{$\frac{2b(b+1)\ln b}{(b-1)^2}$}-approximate on \nice instances.
\end{theorem}

In particular, \changed{choosing $b=5.7$ yields a $6.018$-approximate mechanism}.

\begin{corollary}\label{cor:nice-systems}
    There is a mechanism that is strategyproof and \changed{$6.018$}-approximate on \nice instances.
\end{corollary}

\subsection{Applications of \texorpdfstring{$2$}{2}-Exchange Systems}
\label{sec:applications-nice-systems}

 \changed{Standard subclasses of } \nicesys\ \changed{include} $b$-matchings, intersections of two strongly base-orderable matroids, SBO matchoids, SBO matroid parity systems, and unit interval scheduling. These facts were previously shown by Feldman et al.~\cite{MoranFeldman} and Matuschke et al.~\cite{matuschke2018robust}; we define these classes in what follows for completeness.

An independence system~$(E,\cF)$ is a \defi{matroid} if, for any two independent sets $S,T\in \cF$ with $|S|>|T|$, there exists $e\in S\setminus T$ such that $T\cup \{e\}\in \cF$. 
A matroid~$(E,\cF)$ is \defi{strongly base-orderable} (SBO) if for any two bases $B,B'$ there exists a bijection $\phi\colon B\to B'$ such that, for every $S\subseteq B$, both $(B\setminus S) \cup \phi(S)$ and $(B'\setminus \phi(S)) \cup S$ are bases of the matroid.
Notable examples of SBO matroids are uniform matroids, transversal matroids, and gammoids.

For a simple undirected graph $G=(V,E)$ and a function $b\colon V\to \NN$, a subset $S\subseteq E$ is a \defi{$b$-matching} in $G$ if, for every $v\in V$, we have $|\{e\in S\mid v\in e\}| \leq b(v)$.
More generally, given matroids $(\delta(v),\cF_v)$ on the set $\delta(v)$ of edges incident to each $v\in V$, a subset $S\subseteq E$ is a \defi{matchoid} in $G$ if $\{e\in S\mid v\in e\}\in \cF_v$ for every $v\in V$, and is SBO if the matroids $(\delta(v),\cF_v)$ are SBO for all vertices.
Note that $b$-matchings correspond to matchoids where $(\delta(v),\cF_v)$ is a $b(v)$-uniform matroid for every $v\in V$, so they are a particular case of SBO matchoids.
Furthermore, for a simple undirected $1$-regular graph $G=(V,E)$ and a matroid $(V,\cF)$, the \defi{matroid parity system} associated to $(G,\cF)$ is the system whose independent sets are the subsets $S\subseteq E$ such that the set of vertices covered by $S$, namely $\bigcup S$, belongs to $\cF$.
A more complicated argument shows that SBO matchoids are SBO matroid parity systems~\cite{matuschke2018robust}.

Finally, unit interval scheduling instances are given by a system $(\{I_i\}_{i=1}^m,\cF)$, where $\{I_i\}_{i = 1}^m$ is a collection of unit intervals and $\cF$ is the family of subcollections that are pairwise disjoint.

\changed{Since all classes described above are \nicesys, \Cref{cor:nice-systems} immediately yields the following.}

\begin{corollary}
\label{cor:b-matching-etc}
    There is a mechanism that is strategyproof and \changed{$6.018$}-approximate on $b$-matching instances, SBO matroid intersection instances, SBO matchoid instances, SBO matroid parity instances, and unit interval scheduling instances.
\end{corollary}

\subsection{Multi-Demand Generalized Assignment Problem}

In this section, we consider a \emph{multi-demand version of the generalized assignment problem}.
For such instances, the ground set $E$ corresponds to the edges of an undirected bipartite graph $G = (V,E)$ where $V = L \cup R$ with $L \cap R = \emptyset$ and $E \subseteq \{\{l,r\} : l \in L, r \in R\}$.
The left partition~$L$ corresponds to a set of jobs, and the right partition~$R$ corresponds to a set of machines.
Each machine~$r \in R$ has a capacity~$C_r>0$ and each edge~$e = \{l,r\}$ has a size~$s_{e}>0$. 
An assignment~$S$ is a subset $S \subseteq E$ of edges such that each job is assigned at most once, i.e., $e \cap f \cap L = \emptyset$ for all distinct $e,f\in S$, and the capacity constraints are satisfied, i.e., $\sum_{e \in S : r \in e} s_e \leq C_r$ for all~$r \in R$.
Each agent~$a$ owns an arbitrary subset $E_a \subseteq E$ of edges such that $\smash{\dot\bigcup_{a \in [n]} E_a}=E$.
Note that this is a more general version of the unit-demand generalized assignment problem of Dughmi and Ghosh \cite{DG2010truthful} and Chen et al. \cite{ChenGL14}, where it is assumed that $L = [n]$ and $\smash{E_a \subseteq \{\{a,r\} : r \in R\}}$.

As the main result of this section, we will show that there is a strategyproof mechanism that is $O(\log_2 k)$-approximate, where $k \coloneqq |L|$ is equal to the number of jobs.

\begin{restatable}{theorem}{thmgap}
\label{thm:gap}
There is a mechanism that is strategyproof and \changed{$\cO(\log_2 k)$}-approximate on multi-demand generalized assignment instances \changed{with $k$ jobs}.
\end{restatable}

\begin{proof}
\changedarx{Consider an instance $\cI$ as described above, with an underlying graph $G=(V,E)$ such that $V=L\cup R$ with $|L|=k$ and $E=\dot\bigcup_{a\in [n]}E_a$, sizes $s_e$ for $e\in E$, capacities $C_r$ for $r\in R$, and weights $w_e$ for $e\in E$.}

Let $\OPT$ be an optimal assignment for~$\cI$, and let $\OPT'$ be an optimal assignment for the instance~$\cI'$ where at most one job can be assigned to each machine; i.e., for the instance where $C_r' = 1$ for all $r \in R$ and
\begin{align*}
s'_{lr} =
\begin{cases}
1 & \text{ if } s_{lr} \leq C_r, \\
2 & \text{ else }
\end{cases}
\quad \text{ for all } \{l,r\} \in E.
\end{align*}
In addition, let $\OPT''$ be an optimal assignment for the instance~$\cI''$ where the machines' capacities are halved but edge sizes remain the same; i.e., for the instance where $C_r'' = C_r/2$ for all $r \in R$ and $s''_{e} = s_{e}$ for all $e \in E$.
We claim that
\begin{align}
\label{eq:opt-inequality}
\changedarx{w(\OPT) \leq w(\OPT') + 2 w(\OPT'').}
\end{align}
To see the claim, take an optimal assignment  $\OPT \subseteq E$ of the original instance.
Then, for each machine $r \in R$, there is a (possibly empty) set of jobs $L_r$ assigned to~$r$.
We partition $L_r$ into three sets $L_r^0$, $L_r^1$, and $L_r^2$ as follows.
Let $z = |L_r|$ and label the jobs in $L_r$ arbitrarily as $l_1,\dots,l_z$.
Then, we have $\sum_{t=1}^z s_{l_t,r} \leq C_r$ since $\OPT$ is feasible.
If $\sum_{t=1}^z s_{l_t,r} \leq C_r/2$, set $L_r^1 = L_r$ and $L_r^0 = L_r^2 = \emptyset$.
Otherwise, there is a maximal index $z' \in [z]$ such that $\smash{\sum_{t=1}^{z'-1} s_{l_t,r} \leq C_r/2}$.
By the maximality of $z'$ we have $\smash{\sum_{t=1}^{z'} s_{l_t,r} > C_r/2}$ and, hence, $\smash{\sum_{t=z'+1}^{z} s_{l_t,r} \leq C_r/2}$.
We then set
\begin{align*}
L_r^0 &= \{l_{z'}\}, & L_r^1 &= \{l_1,\dots,l_{z'-1}\}, \text{ and } & L_r^2 &= \{l_{z'+1},\dots,l_z\}.
\end{align*}
In any case, we have $|L_r^0| \leq 1$, $\sum_{l \in L_r^1} s_{l,r} \leq C_r/2$, and $\sum_{l \in L_r^2} s_{l,r} \leq C_r/2$.

The assignment of the jobs in $L_r^0$ to $r$ for all $r \in R$ is a feasible assignment for the instance~$\cI'$.
Similarly, the assignment where the jobs in $L_r^1$ are assigned to $r$ for all $r \in R$ and the assignment where the jobs in $L_r^2$ are assigned to $r$ for all $r \in R$ are feasible assignments for the instance~$\cI''$.
This implies \eqref{eq:opt-inequality}.

\changedarx{
We now round the sizes of the edges $\{l,r\}$.
It is without loss of generality to assume that in the original instance we have $s_{lr} \leq C_r$ for all $\{l,r\}\in E$.
Consider the instance~$\smash{\tilde{\cI}}$ with
\[
\tilde{s}_{lr} = \bigg\lceil \frac{2k}{C_r} \cdot s_{lr} \bigg\rceil \quad \text{ for all } \{l,r\}\in E, \qquad\qquad
\tilde{C}_{r} = 2k
\quad \text{ for all } r\in R.
\]
We note that $1\leq \tilde{s}_e\leq 2k$ for all $e\in E$.
We claim that every assignment that is feasible for $\cI''$ (the instance where all capacities are halved) is also feasible for $\tilde{\cI}$ (the instance with the rounded sizes).
To see this claim, let $S$ be a feasible assignment for $\cI''$.
Then,
\begin{align*}
k = \frac{C_r}{2} \cdot \frac{2k}{C_r} \geq \sum_{e \in S : r \in e} s_{e} \cdot \frac{2k}{C_r} \geq \sum_{e \in S : r \in e} (\tilde{s}_{e} - 1) \geq  -k + \sum_{e \in S : r \in e} \tilde{s}_{e},
\end{align*}
where for the first inequality we used that~$S$ is a feasible assignment for capacities $C_r/2$.
Thus, we have $\sum_{e \in S : r \in e} \tilde{s}_{e} \leq 2k = \tilde{C}_r$ as required.
Moreover, every assignment feasible for $\tilde{\cI}$ is feasible for
$\cI$, since $\tilde{s}_{lr}\geq (2k/C_r)s_{lr}$ and therefore, for
every machine $r$,
\[
\sum_{e\in S:r\in e}s_e
\leq \frac{C_r}{2k}\sum_{e\in S:r\in e}\tilde{s}_e
\leq C_r.
\]

We proceed to further modify the instance $\tilde{\cI}$ as follows.
We consider $z=\lceil \log_2 (2k) \rceil$ and partition $E$ into buckets $B_0,\ldots,B_z$, where $B_t=\{e\in E: \lceil \log_2 \tilde{s}_e \rceil = t\}$ for $t\in \{0,\ldots,z\}$.
For each $t\in \{0,\ldots,z\}$, consider the sub-instance $\tilde{\cI}^t$ of $\tilde{\cI}$ where only those edges $e\in B_t$ are present, and all other edges are removed.
Each instance $\tilde{\cI}^t$ will be further rounded by setting all edges' sizes to $2^t$ and leaving all machines' capacities as in $\tilde{\cI}$.
Let us call this instance $\hat{\cI}^t$.
}

It is straightforward to check that every assignment that is feasible for $(\tilde{\cI}^t)''$, i.e., the instance $\tilde{\cI}^t$ but with halved capacities, is also feasible for $\hat{\cI}^t$, i.e., the instance $\tilde{\cI}^t$ but where the size of each item is increased by a factor of at most $2$.
Let again $(\tilde{\cI}^t)'$ denote the alteration of instance $\tilde{\cI}^t$ where only one assignment to a machine is allowed.
Note that $\hat{\cI}^t$ and $(\tilde{\cI}^t)'$ are $b$-matching instances, so that we can apply \Cref{cor:b-matching-etc} to obtain a strategyproof $O(1)$-approximation for each of them.
Further, by \eqref{eq:opt-inequality}, solving instance $(\tilde{\cI}^t)'$ with probability $1/3$ and instance $\hat{\cI}^t$ with probability $2/3$, by linearity of expectation, we also obtain a strategyproof $O(1)$-approximation for instance $\tilde{\cI}^t$ for all \changedarx{$t \in \{0,\ldots,z\}$}.
Again, by linearity of expectation, solving each of the instances \changedarx{$\tilde{\cI}^0, \dots, \tilde{\cI}^z$} with probability \changedarx{$1/(z+1)$} yields an $O(\log_2 k)$-approximation for instance $\tilde{\cI}$.

Again by \eqref{eq:opt-inequality}, linearity of expectation, and the fact that every assignment that is feasible for \changedarx{$\cI''$} is also feasible for $\tilde{\cI}$, we obtain that solving instance $\tilde{\cI}$ with probability $2/3$ and instance $\cI'$ with probability $1/3$ yields a strategyproof $O(\log_2 k)$-approximation for instance $\cI$.
Deletion, scaling, and bucketing are transformations determined only by public data; hiding an original edge therefore hides the corresponding edge in every derived instance. Every component mechanism is strategyproof, and the mixing probabilities are independent of reports.
This finishes the proof of the result.
\end{proof}

\section{Cardinality Matching}
\label{sec:cardinality-matching}

In this section, we study a restricted version of the matching setting from the previous section, where all edges have intrinsic unit weight.
We give strategyproof mechanisms achieving better approximation guarantees and show a strict separation for two agents between the best-possible approximation that deterministic and randomized mechanisms can achieve.

In \defi{cardinality matching} instances, the ground set $E$ corresponds to the set of edges of a simple, undirected graph $G=(V,E)$, and the independent sets correspond to subsets of edges with no common endpoints; i.e., $S\subseteq E$ is an independent set if $e \cap f = \emptyset$ for every $e,f\in S$ with $e\neq f$.
The weight of a set of edges corresponds to its cardinality, i.e., $w_e=1$ for every $e\in E$.
Therefore, throughout this section, we only use the set of reported edges $E$ as the input of a mechanism, writing $\rM(E)$ and $\OPT(E)$ for the outcome of a mechanism $\rM$ and for the optimal set, respectively.
An instance within this class is fully represented by the graph $G=(V,E)$; we thus refer to the set of matchings for a given graph by $\cF(G)$.
\Cref{lem:hiding-single-elements} extends immediately to this case, stating that a mechanism $\rM$ is strategyproof if we have $|\rM_a(E)| \geq |\rM_a(E\setminus \{e\})|$ for every set of items $E$, agent $a$, and $e\in E_a$.

\begin{figure}[t]
\centering
  \begin{tikzpicture}

\node[circle, draw, minimum size=0.3cm, inner sep=0pt, line width=1pt] (v1) at (90:1.5) {};
\node[circle, draw, minimum size=0.3cm, inner sep=0pt, line width=1pt] (v2) at (30:1.5) {};
\node[circle, draw, minimum size=0.3cm, inner sep=0pt, line width=1pt] (v3) at (330:1.5) {};
\node[circle, draw, minimum size=0.3cm, inner sep=0pt, line width=1pt] (v4) at (270:1.5) {};
\node[circle, draw, minimum size=0.3cm, inner sep=0pt, line width=1pt] (v5) at (210:1.5) {};
\node[circle, draw, minimum size=0.3cm, inner sep=0pt, line width=1pt] (v6) at (150:1.5) {};

\draw[ultra thick, myblue] (v1) -- (v2) node[midway, above right, black] {$e_1$};
\draw[ultra thick, myblue] (v2) -- (v3) node[midway, right, black] {$e_2$};
\draw[ultra thick, myblue] (v3) -- (v4) node[midway, below right, black] {$e_3$};
\draw[ultra thick, myred] (v4) -- (v5) node[midway, below left, black] {$e_4$};
\draw[ultra thick, myred] (v5) -- (v6) node[midway, left, black] {$e_5$};
\draw[ultra thick, myred] (v6) -- (v1) node[midway, above left, black] {$e_6$};

\begin{scope}[xshift = 5cm]

\node[circle, draw, minimum size=0.3cm, inner sep=0pt, line width=1pt] (v1) at (90:1.5) {};
\node[circle, draw, minimum size=0.3cm, inner sep=0pt, line width=1pt] (v2) at (30:1.5) {};
\node[circle, draw, minimum size=0.3cm, inner sep=0pt, line width=1pt] (v3) at (330:1.5) {};
\node[circle, draw, minimum size=0.3cm, inner sep=0pt, line width=1pt] (v4) at (270:1.5) {};
\node[circle, draw, minimum size=0.3cm, inner sep=0pt, line width=1pt] (v5) at (210:1.5) {};
\node[circle, draw, minimum size=0.3cm, inner sep=0pt, line width=1pt] (v6) at (150:1.5) {};

\draw[ultra thick, myblue] (v1) -- (v2) node[midway, above right, black] {$e_1$};
\draw[ultra thick, myblue] (v2) -- (v3) node[midway, right, black] {$e_2$};
\draw[ultra thick, myblue] (v3) -- (v4) node[midway, below right, black] {$e_3$};
\draw[ultra thick, myred] (v4) -- (v5) node[midway, below left, black] {$e_4$};
\draw[ultra thick, myred] (v6) -- (v1) node[midway, above left, black] {$e_6$};

\end{scope}

\end{tikzpicture}
 \caption{Instances used to prove the lower bounds on the approximation factor attainable by strategyproof mechanisms on cardinality matching instances. Edges of the same color belong to the same agent. For the deterministic bound, we observe that a mechanism must select three edges on the instance on the left to beat $\frac{3}{2}$-approximation and assume without loss of generality that it selects $\{e_1,e_3,e_5\}$. In the instance on the right, it must select $\{e_2,e_4,e_6\}$, so the orange agent benefited from hiding $e_5$. The proof is similar for randomized mechanisms.}
\label{fig:lower-bounds-cardinality-matching}
\end{figure}
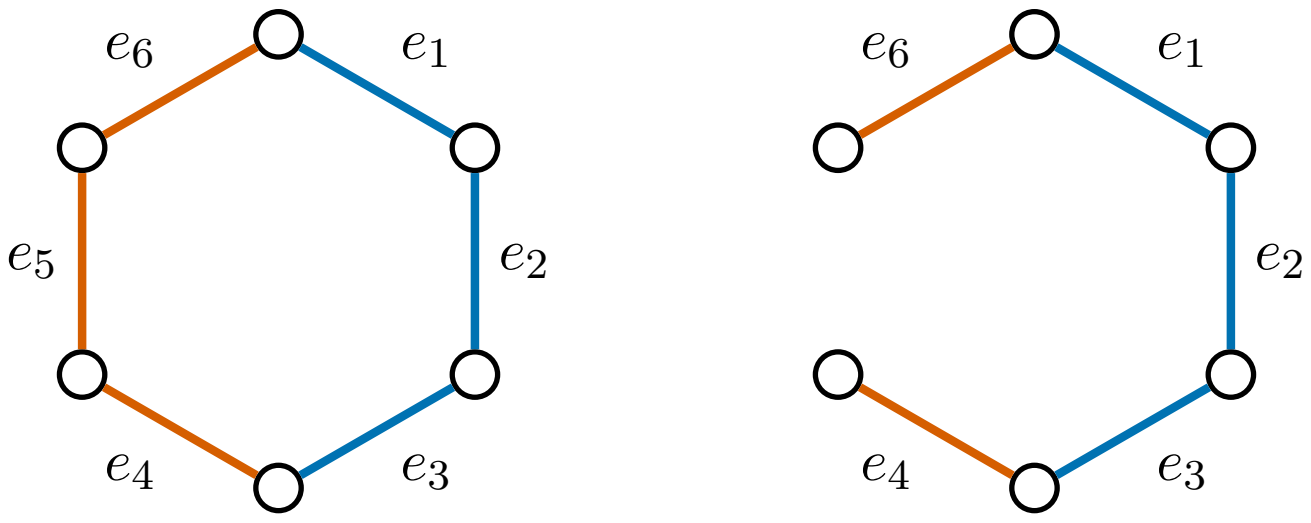

We first state lower bounds on the approximation guarantees that deterministic and randomized strategyproof mechanisms can achieve in this setting.
The instances we use in the proof are shown in \Cref{fig:lower-bounds-cardinality-matching}.
\begin{restatable}{proposition}{propCardinalityLb} \label{prop:gcardinality-lb}
    Let $\rM$ be a mechanism that is strategyproof and $\alpha$-approximate on cardinality matching instances with at least two agents.
    Then, $\smash{\alpha \geq \frac{12}{11} \approx 1.0909}$.
    If $\rM$ is deterministic, $\smash{\alpha \geq \frac{3}{2}}$.
\end{restatable}

\begin{proof}
    We obtain both results from the same instance consisting of a $6$-cycle with three consecutive edges owned by each of the two agents.
    Specifically, we consider the graph $G\coloneqq(V,E)$ with vertices $V\coloneqq\{v_i\mid i\in [6]\}$ and edges $E \coloneqq \{e_i=\{v_i,v_{i+1}\} \mid i\in [5]\} \cup \{e_6=\{v_6,v_1\}\}$ partitioned into $E_1 \coloneqq \{e_1,e_2,e_3\}$ and $E_2 \coloneqq \{e_4,e_5,e_6\}$.
    The instance is shown in \Cref{fig:lower-bounds-cardinality-matching}.

    We begin with the result for deterministic mechanisms.
    Assume, towards a contradiction, that $\M$ is a strategyproof and $\alpha$-approximate mechanism with $\alpha < \frac{3}{2}$.
    An optimal matching in the given instance has cardinality $3$, and in order to have a better-than-$\frac{3}{2}$ approximation, the mechanism $\M$ needs to select one of the two optimal matchings, i.e., either $\M(E)=\{e_1,e_3,e_5\}$ or $\M(E)=\{e_2,e_4,e_6\}$.
    Due to symmetry, we assume without loss of generality that the mechanism selects the first matching, i.e., $ \M(E) = \{e_1,e_3,e_5\}$.

    Now, we consider the instance $G'\coloneqq(V,E')$ with $E' \coloneqq E \setminus \{e_5\}$.
    Note that the optimal matching in this instance is $\{e_2,e_4,e_6\}$ and that this is the only matching with cardinality $3$.
    The mechanism needs to select this matching in order to have a better-than-$\frac{3}{2}$ approximation, but then we have
    \begin{equation*}
        2 = |\M(E') \cap E_2| > |\M(E) \cap E_2| = 1,
    \end{equation*}
    which is a contradiction to the strategyproofness of $\M$, since agent $2$ increased the number of its selected edges by hiding the edge $e_5\in E_2$.
    This proves the statement of the proposition for deterministic mechanisms.

    We continue with the result for randomized mechanisms.
    Assume there is a randomized mechanism $\M$ that is strategyproof and $\alpha$-approximate for $\alpha < \frac{12}{11}$.
    Since the maximum cardinality of a matching is $3$, we have
    \begin{equation*}
        \E{|\M(E) \cap E_1|} + \E{|\M(E) \cap E_2|} = \E{|\M(E)|} \leq 3,
    \end{equation*}
    and we conclude that $ \E{|\M(E) \cap E_1|} \leq \frac{3}{2} $ or $ \E{|\M(E) \cap E_2|} \leq \frac{3}{2} $.
    Because of symmetry, we assume without loss of generality that $ \E{|\M(E) \cap E_2|} \leq \frac{3}{2} $.

    Then, consider the instance $G'\coloneqq(V,E')$ with $E' \coloneqq E \setminus \{e_5\}$.
    We let $p$ denote the probability with which $\M$ selects the only maximum-cardinality matching $\OPT(E')=\{e_2,e_4,e_6\}$.
    Due to the strategyproofness of $\M$ and since $|\OPT(E')\cap E_2| = 2$, we obtain
    \begin{equation*}
        \E{|\M(E) \cap E_2|} \geq \E{|\M(E') \cap E_2|} \geq 2p,
    \end{equation*}
    and we obtain $p \leq \frac{3}{4}$ by our assumption that $\E{|\M(E) \cap E_2|} \leq \frac{3}{2}$.
    For the approximation of $\M$, we observe that
    \begin{equation*}
        \frac{|\OPT(E')|}{\E{|\M(E')|}} \geq \frac{3}{3p+2(1-p)} = \frac{3}{2+p} \geq \frac{12}{11},
    \end{equation*}
    which is a contradiction to our assumption that $\M$ is $\alpha$-approximate for $\alpha < \frac{12}{11}$.
\end{proof}

On the upper-bound side, a simple greedy baseline we call \nalggreedybyagent\ and describe in \Cref{alg:greedy-by-agent} already yields the following guarantee.
The result is stated in the more general context of $k$-system instances, i.e., instances $(E,\cF,w)$ where, for each subset $S \subseteq E$, the bases of $S$ in the system \changedarx{$(S,\cF|_S)$} do not differ in size by a factor greater than~$k$.
\begin{algorithm}[t]
\caption{\nalggreedybyagent}
\label{alg:greedy-by-agent}
\begin{algorithmic}
    \Require independence system $(E,\cF)$ with $E$ partitioned into $E_1,\dotsc,E_n$
    \Ensure independent set $S^* \in \cF$
    \State $S^* \gets \emptyset$
    \For{$a \in [n]$}
        \State $ S_a \gets \arg\max\{|T| \mid T \subseteq E_a, S^* \cup T \in \cF \}$
        \State $S^* \gets S^* \cup S_a$
    \EndFor
    \State \textbf{return} $S^*$
\end{algorithmic}
\end{algorithm}

\begin{restatable}{proposition}{propGreedyByAgent} \label{prop:greedy-by-agent}
    \nalggreedybyagent\ is strategyproof and $k$-approximate on $k$-system instances with unit weights.
\end{restatable}

\begin{proof}
    Throughout this proof, we let $\ALG(E)$ denote the outcome of \nalggreedybyagent\ for any set of items $E$ for compactness. The mechanism is formally described in \Cref{alg:greedy-by-agent}.
    
    For the first claim, we consider an arbitrary instance $\calI=(E,\calF,w)$, with the ground set $E$ partitioned into $E_1,\dotsc,E_n$.
    
    By \Cref{lem:hiding-single-elements}, it is sufficient to show that, for all $a \in [n]$ and $e \in E_a$, $|\ALG_a(E)| \geq |\ALG_a(E \setminus \{e\})|$.
    Hence, consider an agent $a \in [n] $ and an item $e \in E_a$.
    For all agents $b \in [a-1]$, we have $\ALG_b(E) = \ALG_b(E\setminus\{e\})$ since the selection does not depend on the items revealed by agent $a$. Therefore, denoting the union of these previously selected items by $S_{a-1} = \bigcup_{b \in [a-1]} \ALG_b(E) = \bigcup_{b \in [a-1]} \ALG_b(E\setminus \{e\})$, we have that
    \begin{align*}
        |\ALG_a(E)| &= \max\{|T| \mid T \subseteq E_a, S_{a-1} \cup T \in \calF \}, \\
        |\ALG_a(E\setminus\{e\})| &= \max\{|T| \mid T \subseteq E_a \setminus\{e\}, S_{a-1} \cup T \in \calF \},
    \end{align*}
    and thus $|\ALG_a(E)| \geq |\ALG_a(E \setminus \{e\})|$, as claimed.

    For the approximation of \nalggreedybyagent, we consider an instance $\calI=(E,\calF,w)$ such that $(E,\calF)$ is a $k$-system and the ground set $E$ is partitioned into $E_1,\dotsc,E_n$.
    
    From the definition of a $k$-system, if we can show that $ \ALG(E) $ is a base of $(E,\calF)$ then we have $ k \, |\ALG(E)| \geq |\OPT(E)| $, which concludes the proof of the $k$-approximation.
    Assume that $ \ALG(E) $ is not a base.
    Then, there exists $ e \in E \setminus \ALG(E) $ such that $\ALG(E) \cup \{e\} \in \calF$.
    Let $ a $ denote the owner of item $e$ and let $ S_{a-1} \coloneqq \bigcup_{b \in [a-1]} \ALG_b(E)$.
    Since $\calF$ is downward closed and $\ALG_b(E) \subseteq \ALG(E) $ for each $b \in [n]$, we have $ S_{a-1} \cup (\ALG_a(E) \cup \{e\}) \in \calF$.
    In addition, $ \ALG_a(E) \cup \{e\} \subseteq E_a$ and $|\ALG_a(E) \cup \{e\}| > |\ALG_a(E)|$, so we conclude that $ \ALG_a(E) \notin \arg\max\{|T| \mid T \subseteq E_a, S_{a-1} \cup T \in \calF \}$, contradicting the definition of this set.
\end{proof}

\changed{We next improve the deterministic guarantee for two agents.}

\begin{restatable}{theorem}{theoDeterministicCardinalityMatching}\label{theo:deterministic-cardinality-matching}
    There exists a deterministic mechanism that is strategyproof and $\frac{3}{2}$-approximate on cardinality matching instances with $n=2$ agents.
\end{restatable}
\changed{The mechanism, described in \Cref{alg:ext-greedy-by-agent}, reserves for one agent the size of a maximum individual matching and uses the choice among such matchings to benefit the other agent as much as possible.}
\changed{This quota-and-tie-breaking idea avoids the bad $3$-path configurations behind the $2$-approximation barrier.}

\begin{algorithm}[t]
\caption{\nalgextendedgreedybyagent}
\label{alg:ext-greedy-by-agent}
\begin{algorithmic}
    \Require simple undirected graph $G=(V,E)$, partition $E_1,\dotsc,E_n$ of $E$
    \Ensure matching $S^*\in \cF(G)$
    \State $S^* \gets \emptyset$
    \For{$a \in [n]$}
        \State $ k_a \gets \max\{|T| \mid T \subseteq E_a, T \in \cF(G) \}$
    \EndFor
    \State $a^* \gets \min\{a \in [n] \mid k_a = \max_{b \in [n]} k_b\}$
    \For{$a \in [n] \setminus \{a^*\}$}
        \State $S_a \gets \arg\max\{|T| \mid T \subseteq E_a, \exists \ X \subseteq E_{a^*}: |X|=k_{a^*} \text{ and } S^* \cup T \cup X \in \cF(G) \}$
        \State $S^* \gets S^* \cup S_a$
    \EndFor
    \State $S_{a^*} \gets \arg\max\{|T| \mid T \subseteq E_{a^*}, T \cup S^* \in \cF(G) \}$
    \State $S^* \gets S^* \cup S_{a^*}$
    \State \textbf{return} $S^*$
\end{algorithmic}
\end{algorithm}

\begin{proof}[Proof of \Cref{theo:deterministic-cardinality-matching}]
    We claim the result for \nalgextendedgreedybyagent, presented in \Cref{alg:ext-greedy-by-agent}.
    Throughout this proof, we denote its outcome for a graph $G=(V,E)$ by $\ALG(E)$ for compactness.
    We consider a cardinality matching instance given by a graph $G\coloneqq(V,E)$ with the edge set $E$ partitioned into $E_1,\dotsc,E_n$.
     
    In consistency with the definitions in \Cref{alg:ext-greedy-by-agent}, for $E' \subseteq E$ and an agent $a \in [n]$, we let $k_a(E')$ denote the cardinality of the maximum-cardinality matching restricted to edges $E'_a$ and we let $a^*(E')$ denote the agent that has the largest cardinality matching on $E'$, breaking ties in favor of agents with smaller index as in the mechanism.

    We first show that the mechanism is strategyproof, even for more than two agents.
    By \Cref{lem:hiding-single-elements} it is sufficient to show that, for all $a \in [n]$ and $e \in E_a$, $|\ALG_a(E)| \geq |\ALG_a(E \setminus \{e\})|$.
    For agent $a^*(E)$, the mechanism guarantees that $|\ALG_{a^*}(E)| = k_{a^*}(E)$ and, since this value cannot be increased by hiding an edge, we have for every $e \in E_{a^*}$ that
    \begin{equation*}
        |\ALG_{a^*}(E)| = k_{a^*}(E) \geq k_{a^*}(E \setminus \{e\}) \geq |\ALG_{a^*}(E \setminus \{e\})|.
    \end{equation*}
    Now, consider an agent $a \in [n] \setminus \{a^*(E)\}$ and an edge $e \in E_a$.
    We observe that $a^*(E) = a^*(E \setminus \{e\})$ since we have $ k_a(E) \geq k_a(E \setminus \{e\})$ and, for each $b \in [n] \setminus \{a\}$, we have $ k_b(E) = k_b(E \setminus \{e\})$.
    We thus denote this agent simply by $a^*$ and the value $k_{a^*}(E)=k_{a^*}(E\setminus \{e\})$ by $k^*$.
    Further, for all agents $b \in [a-1] \setminus \{a^*\}$, we have that $\ALG_b(E) = \ALG_b(E \setminus \{e\})$ since the selection for agent $b$ only depends on the edges in $E_1,\dotsc,E_b$ and $E_{a^*}$.
    Therefore, when selecting the matching for agent $a$, the edges that were already selected and the number of edges that are reserved for agent $a^*$ are the same for both inputs $E$ and $E\setminus \{e\}$:
    Hiding an item does not affect the constraints under which the mechanism selects a matching of maximum cardinality for agent $a$ but it only restricts the set of edges the mechanism can select the matching from.
    Formally, denoting the union of these previously selected edges by $S_{a-1} \coloneqq \bigcup_{b \in [a-1] \setminus \{a^*\}} \ALG_b(E) = \bigcup_{b \in [a-1] \setminus \{a^*\}} \ALG_b(E\setminus \{e\})$, we have that
    \begin{align*}
        |\ALG_a(E)| = \max\{|T| \mid T \subseteq E_a, \exists \ X \subseteq E_{a^*}: |X|=k^* \text{ and } S_{a-1} \cup T \cup X \in \calF(G) \}
    \end{align*}
    and
    \begin{align*}
        |\ALG_a(E\setminus\{e\})| = \max\{|T| \;\vert\; &T \subseteq E_a\setminus \{e\}, \exists \ X \subseteq E_{a^*}: \\ 
        &|X|=k^* \text{ and } S_{a-1} \cup T \cup X \in \calF(G) \},
    \end{align*}
    and thus $|\ALG_a(E)| \geq |\ALG_a(E \setminus \{e\})|$.

    We continue with the approximation ratio for $n=2$.
    Without loss of generality, we assume that $ a^*(E) = 1 $, i.e., $k_1(E) \geq k_2(E)$.
    We first show that the selected matching $\ALG(E)$ is maximal.
    Assume, towards a contradiction, that there exists an item $e \notin \ALG(E)$ with $\ALG(E) \cup \{e\} \in \calF(G)$.
    Since the mechanism selects a matching of maximum cardinality from the edges $E_1$, we have $e \notin E_1$.
    Then, we have $e \in E_2$.
    Since $\ALG_1(E)\cup (\ALG_2(E)\cup \{e\})\in \calF(G)$, $|\ALG_1(E)|=k_1(E)$, and $|\ALG_2(E)\cup \{e\}| > |\ALG_2(E)|$, we have that
    \begin{equation*}
        \ALG_2(E) \notin \arg\max\{|T| \mid T \subseteq E_2, \exists \ X \subseteq E_{1}: |X|=k_{1}(E) \text{ and } T \cup X \in \calF(G) \},
    \end{equation*}
    a contradiction to the definition of this set.

    For the remainder of the proof, we consider the edge set $E' \coloneqq \ALG(E)\cup \OPT(E) =(\ALG(E)\cap \OPT(E)) \cup (\ALG(E)\Delta \OPT(E))$.
    Since $\ALG(E)$ is maximal, the symmetric difference $\ALG(E)\Delta \OPT(E)$ consists of disjoint paths (of length at least two) and cycles that alternate between an edge in $\ALG(E)$ and an edge in $\OPT(E)$.
    
    We can have alternating paths and cycles with an even length and alternating paths with an odd length, where the first and last edge of each path with odd length have to be contained in $\OPT(E)$ due to the optimality of this set.
    In the following, we refer to all these structures as components and to a particular component as $C\subseteq E'$.
    
    Observe that, for every component $C$ which is not an alternating path of length three,
    \begin{equation}
        \label{eq:approximation-non-three-path}
        \frac{|\OPT(E)\cap C|}{|\ALG(E)\cap C|} \leq \frac{3}{2}.
    \end{equation}
    Therefore, the approximation of $\frac{3}{2}$ directly holds if there are no alternating paths of length three in the set $\ALG(E)\Delta \OPT(E)$.
    Otherwise, let $\ell \geq 1$ denote the total number of alternating $3$-paths.
    In the following claim, we show that agent $2$ has a matching of size at least $2$ in every alternating path of odd length.
    For each alternating path of length three, this implies that the first and the last edge are owned by agent $2$.
    The edge in the middle of the path is then owned by agent $1$, since otherwise, the mechanism would not have selected the middle edge.
    We now proceed with the claim.

    \begin{claim}
        \label{claim:det-cardinality-matching-odd-paths}
        If $C\subseteq \ALG(E)\Delta \OPT(E)$ is an alternating path of odd length, then $k_2(C) \geq 2$.
    \end{claim}
    \begin{proof}[Proof of Claim]
    \renewcommand{\qedsymbol}{$\blacksquare$}
        The claim states that agent $2$ has a matching of size at least two in $C$. Note that
        \[
            |\OPT(E) \cap C| = \frac{|C|+1}{2} = \frac{|C|-1}{2}+1= |\ALG(E) \cap C|+1.
        \]
        
        If all edges in $ \OPT(E) \cap C $ belong to the first agent, then we could match $ \frac{|C|+1}{2} $ edges of agent $1$ in $C$, which would overall result in a feasible matching of agent $1$ of cardinality of at least $ k_1(E) + 1 $, a contradiction to the definition of $k_1(E)$.
        Thus, at least one edge $ e \in \OPT(E) \cap C $ belongs to agent $2$, which already implies $k_2(C) \geq 1$.
        Assume, towards a contradiction, that $k_2(C) = 1$.
        In that case, agent $2$ can only possess the edge $ e \in \OPT(E) \cap C $ and at most one more edge in $C$ that is incident to $e$.
        However, the remaining edges of agent $1$ in $\OPT(E) \cap C$ still provide a matching of size $\frac{|C|-1}{2}$.

        If agent $2$ owns an edge incident to $ e $, then $|\ALG_2(E)\cap C| \geq 1$ and thus $|\ALG_1(E)\cap C| \leq \frac{|C|-1}{2} - 1 $, so that again there is a feasible matching of agent $1$ of cardinality of at least $ k_1(E) + 1 $, a contradiction.
        Otherwise, agent $2$ only has the aforementioned edge $e\in \OPT(E) \cap C$.
        
        The edge $e$ separates the path $C$ into two disjoint paths $L$ and $R$ of even length (potentially $0$).
        Now, we define a set $X \subseteq E_1$ by taking $\ALG_1(E)$ and replacing the edges in $\ALG_1(E) \cap L$ and $\ALG_1(E) \cap R$ with the edges $L \setminus \ALG_1(E) $ and $R \setminus \ALG_1(E)$.
        Since $L$ and $R$ have even length, we have $|X| = |\ALG_1(E)| = k_{1}(E)$.
        By construction, $X$ has no edge incident to $e$ and also $T = \ALG_2(E)$ has no edge incident to $e$.
        Therefore, we have $X \cup T \cup \{e\} \in \calF(G)$.
        We can, therefore, increase the size of $\ALG_2(E)$, while still ensuring the same number of edges in $\ALG_1(E)$, i.e.,
        \begin{equation*}
            \ALG_2(E) \notin \arg\max\{|T| \mid T \subseteq E_2, \exists \ X \subseteq E_{1}: |X|=k_{1}(E) \text{ and } T \cup X \in \calF(G) \},
        \end{equation*}
        a contradiction.
        This concludes the proof of the claim.
    \end{proof}

    By the claim, we know that the edge set of all alternating $3$-paths in $\ALG(E) \Delta \OPT(E)$ contains a matching of size $2\ell$ if we restrict to the edges of agent $2$.
    But we only have a matching of size $\ell$, if we restrict to the edges of agent $1$.
    On the other hand, we have
    \begin{equation*}
        k_2(E') \leq k_2(E) \leq k_1(E) = k_1(E'),
    \end{equation*}
    stating that if we consider all components, the size of the maximum-cardinality matching restricted to edges of agent $1$ is at least as large as the size of the maximum-cardinality matching restricted to edges of agent $2$.
    Note that the equality at the end holds because $k_1(E) = |\ALG_1(E)|$ and $\ALG_1(E) \subseteq E_1 \cap E'$.
    This imbalance created by the alternating $3$-paths needs to be compensated by other components.
    Thus, there exist components $C_1,\dotsc,C_p$ in $E'$ with $p \geq 1$ such that
    \begin{itemize}
        \item[(i)] $k_1(C_q) > k_2(C_q)$ for each $q \in [p]$,
        \item[(ii)] $k_1\big(\bigcup_{q \in [p]} C_q\big) \geq \ell + k_2\big(\bigcup_{q \in [p]} C_q\big) $.
    \end{itemize}
    Based on the first property, we define $d_q \coloneqq k_1(C_q) - k_2(C_q) $ for $q\in [p]$.
    Note that, by property~(ii), $\sum_{q \in [p]} d_q \geq \ell$ and thus, each alternating $3$-path can be assigned to a component in $ \{C_1,\dotsc,C_p\} $ without assigning more than $d_q$ alternating paths to $C_q$ for each $q \in [p]$.
    We claim that the approximation ratio of $\frac{3}{2} $ holds if we consider a component $C_q$ for $q \in [p]$ together with at most $d_q$ alternating $3$-path components, i.e., that whenever we take a component $C_q$ together with at most $d_q$ alternating paths with joint edge set $D$, we have
    \[
        |\OPT(E)\cap (C_q\cup D)| \leq  \frac{3}{2}|\ALG(E)\cap (C_q\cup D)|.
    \]
    Since these sets of components are disjoint, this would settle the approximation for all alternating paths of length $3$ and components $C_1,\dotsc,C_p$.
    As we have \changed{\eqref{eq:approximation-non-three-path}} for all remaining components, this would complete the proof.

    We finish by proving this claim.
    For $q \in [p]$, consider the component $C_q$ with $d_q \geq 1$ and let $D$ denote the edge set of its associated alternating $3$-paths, which are at most $d_q$.
    Thus, we have $|\OPT(E) \cap D| = 2\,|\ALG(E) \cap D|$.
    If $C_q$ is an alternating path of even length, an alternating cycle, or a single edge in $\ALG(E)\cap \OPT(E)$, then we have $|\OPT(E) \cap C_q| = |\ALG(E) \cap C_q| \geq k_1(C_q) \geq d_q$ and we conclude that
    \begin{align*}
        |\OPT(E)\cap (C_q\cup D)| & = |\OPT(E) \cap C_q| + |\OPT(E) \cap D|\\
        &= |\ALG(E) \cap C_q| + 2 \, |\ALG(E) \cap D| \\
        &\leq \frac{3}{2} \, |\ALG(E) \cap C_q| +  \frac{3}{2} \, |\ALG(E) \cap D|\\
        & = \frac{3}{2}|\ALG(E)\cap (C_q\cup D)|
    \end{align*}
    where we used $ |\ALG(E) \cap C_q| \geq d_q \geq |\ALG(E) \cap D| $ for the inequality.
    The remaining case is that $C_q$ is an alternating path with odd length, i.e., $|\OPT(E) \cap C_q| = |\ALG(E) \cap C_q| + 1$.
    By \Cref{claim:det-cardinality-matching-odd-paths}, we have $ k_2(C_q) \geq 2 $ and thus, $k_1(C_q) = k_2(C_q) + d_q \geq 2 + d_q $.
    We conclude that
    \begin{align*}
        |\OPT(E)\cap (C_q\cup D)| &= |\OPT(E) \cap C_q| + |\OPT(E) \cap D| \\
        &= |\ALG(E) \cap C_q| + 1 + 2 \, |\ALG(E) \cap D| \\
        &\leq \frac{3}{2} \, |\ALG(E) \cap C_q| +  \frac{3}{2} \, |\ALG(E) \cap D| = \frac{3}{2}|\ALG(E)\cap (C_q\cup D)|,
    \end{align*}
    where we used that $ \frac{1}{2}\,|\ALG(E) \cap D| + 1 \leq \frac{1}{2} d_q + 1 \leq \frac{1}{2} k_1(C_q) \leq \frac{1}{2} \, |\ALG(E) \cap C_q|$.
    This concludes the proof of the claim and the proof of the theorem.
\end{proof}

\changed{A randomized variant of this mechanism, described in \Cref{alg:rand-greedy-by-agent}, chooses the privileged agent uniformly at random and achieves the ratio $\frac{2n}{n+1}$.}
\begin{algorithm}[t]
\caption{\nalgrandgreedybyagent}
\label{alg:rand-greedy-by-agent}
\begin{algorithmic}
    \Require simple undirected graph $G=(V,E)$, partition $E_1,\dotsc,E_n$ of $E$
    \Ensure matching $S^*\in \cF(G)$
    \State $S^* \gets \emptyset$
    \State $\pi \gets \text{uniformly random permutation of } [n]$
    \State $ k_{\pi(1)} \gets \max\{|T| \mid T \subseteq E_{\pi(1)}, T \in \cF(G) \}$
    \For{$i = 2,\dotsc,n$}
        \State $ S_{\pi(i)} \gets \arg\max\{|T| \mid T \subseteq E_{\pi(i)}, \exists \ X \subseteq E_{\pi(1)}: |X|=k_{\pi(1)} \text{ and } S^* \cup T \cup X \in \cF(G) \}$
        \State $ S^* \gets S^* \cup S_{\pi(i)}$
    \EndFor
    \State $S_{\pi(1)} \gets \arg\max\{|X| \mid X \subseteq E_{\pi(1)}, S^* \cup X \in \cF(G) \}$
    \State $ S^* \gets S^* \cup S_{\pi(1)}$
    \State \textbf{return} $S^*$
\end{algorithmic}
\end{algorithm}

\begin{restatable}{theorem}{thmCardinalityMatchingRand}\label{thm:cardinality-matching-rand}
    There exists a strategyproof and $\frac{2n}{n+1}$-approximate mechanism on cardinality matching instances with $n$ agents.
\end{restatable}

\begin{proof}
    We claim the result for \nalgrandgreedybyagent, presented in \Cref{alg:rand-greedy-by-agent}.
    Throughout this proof, we denote its outcome for a graph $G=(V,E)$ by $\ALG(E)$ for compactness.
    We consider a cardinality matching instance given by a graph $G\coloneqq(V,E)$ with the edge set $E$ partitioned into $E_1,\dotsc,E_n$.
    Consistently with the definitions in \Cref{alg:rand-greedy-by-agent}, for $E' \subseteq E$ and an agent $a \in [n]$, we let $k_a(E')$ denote the cardinality of the maximum-cardinality matching restricted to edges $E'_a$.
    
    For a fixed permutation $\pi$, we let $\ALG_\pi(E')$ denote the output of the mechanism with $E'$ as input and, for $i \in [n]$, we let $\ALG_{\pi(i)}(E') \coloneqq \ALG_\pi(E') \cap E_{\pi(i)} $.

    We first show that the mechanism is strategyproof by showing that, for any fixed permutation $\pi$ and any $i \in [n]$ and $ e \in E_{\pi(i)}$, we have $ |\ALG_{\pi(i)}(E)| \geq |\ALG_{\pi(i)}(E \setminus \{e\})|$.
    This immediately implies strategyproofness when taking a permutation uniformly at random.
    For $i=1$ and an edge $e \in E_{\pi(1)}$, we have
    \begin{equation*}
        |\ALG_{\pi(1)}(E)| = k_{\pi(1)}(E) \geq k_{\pi(1)}(E \setminus \{e\}) = |\ALG_{\pi(1)}(E\setminus \{e\})|,
    \end{equation*}
    where we used that the mechanism always returns a matching of maximum cardinality for the agent that comes first in the permutation $\pi$ and that this cardinality cannot increase by hiding an edge.

    Now, consider $i \in [n] \setminus \{1\}$ and an edge $ e \in E_{\pi(i)}$.
    We have, for all $j \in [i-1] \setminus \{1\}$, that $\ALG_{\pi(j)}(E) = \ALG_{\pi(j)}(E \setminus \{e\})$ since the selection for each agent $\pi(j)$ only depends on the edges in $E_{\pi(1)},\dotsc,E_{\pi(j)}$.
    Therefore, when selecting the matching for agent $\pi(i)$, the edges that were already selected and the number of edges that are reserved for agent $\pi(1)$ are the same for both inputs $E$ and $E\setminus \{e\}$:
    Hiding an item does not affect the constraints under which the mechanism selects a matching of maximum cardinality for agent $\pi(i)$ but it only restricts the set of edges the mechanism can select the matching from.
    Formally, denoting the union of these previously selected edges by $S \coloneqq \bigcup_{j = 2}^{i-1} \ALG_{\pi(j)}(E) = \bigcup_{j = 2}^{i-1} \ALG_{\pi(j)}(E\setminus \{e\})$, we have that
    \begin{equation*}
        |\ALG_{\pi(i)}(E)| = \max\{|T| \mid T \subseteq E_{\pi(i)}, \exists \ X \subseteq E_{\pi(1)}: |X|=k_{\pi(1)} \text{ and } S \cup T \cup X \in \calF(G) \}
    \end{equation*}
    and
    \begin{align*}
        |\ALG_{\pi(i)}(E\setminus\{e\})| = \max\{|T| \;\vert\; &T \subseteq E_{\pi(i)}\setminus \{e\}, \exists \ X \subseteq E_{\pi(1)}:\\
        &|X|=k_{\pi(1)} \text{ and } S \cup T \cup X \in \calF(G) \},
    \end{align*}
    and thus $|\ALG_{\pi(i)}(E)| \geq |\ALG_{\pi(i)}(E \setminus \{e\})|$.
    We conclude that the mechanism is strategyproof.

    To show the approximation of $\frac{2n}{n+1}$, we start by showing that the selected matching $\ALG_\pi(E)$ for any permutation $\pi$ is maximal.
    Assume, towards a contradiction, that there exists an item $e \notin \ALG_\pi(E)$ with $\ALG_\pi(E) \cup \{e\} \in \calF(G)$.
    Since the mechanism selects a matching of maximum cardinality from the edges $E_{\pi(1)}$, we have $e \notin E_{\pi(1)}$.
    Let then $i\in [n]\setminus \{1\}$ be such that $e \in E_{\pi(i)}$.
    Since $\bigcup_{j\in [i-1]}\ALG_{\pi(j)}(E) \cup (\ALG_{\pi(i)}(E)\cup \{e\}) \in \calF(G)$, $|\ALG_{\pi(1)}(E)| = k_{\pi(1)}(E)$, and $|\ALG_{\pi(i)}(E)\cup \{e\}| > |\ALG_{\pi(i)}(E)|$, we have that
    \begin{align*}
        \ALG_{\pi(i)}(E) \notin \arg\max\bigg\{|T| \;\Big\vert\; &T \subseteq E_{\pi(i)}, \exists \ X \subseteq E_{\pi(1)}:\\
        &|X|=k_{\pi(1)}(E) \text{ and } T \cup X \cup \bigcup_{j=2}^{i-1}\ALG_{\pi(j)}(E) \in \calF(G) \bigg\},
    \end{align*}
    a contradiction to the definition of this set.

    We claim that, for every permutation $\pi$, there exists a \textit{charging function} $\gamma\colon \OPT(E)\times \ALG_\pi(E) \to [0,1]$ satisfying three properties:
    \begin{enumerate}[label={\it (\roman*)}]
        \item $\sum_{e\in \OPT(E)} \gamma(e,f)\leq 1$ for every $f\in \ALG_\pi(E)$,\label{item:charging-i}
        \item $\sum_{f\in \ALG_\pi(E)}\gamma(e,f)\geq \frac{1}{2}$ for every $e\in \OPT(E)$, and\label{item:charging-ii}
        \item $\sum_{f\in \ALG_\pi(E)}\gamma(e,f)=1$ for every $e\in \OPT(E)\cap E_{\pi(1)}$.\label{item:charging-iii}
    \end{enumerate}
    If such a function exists for every permutation $\pi$, we can immediately conclude, since we would have
    \begin{align*}
        \EE[|\ALG_\pi(E)|] & \geq \EE\biggl[\sum_{e\in \OPT(E)}\sum_{f\in \ALG_\pi(E)} \gamma(e,f)\biggr] \\
        & \geq \EE\bigl[|\OPT(E)\cap E_{\pi(1)}| + \frac{1}{2}|\OPT(E)\setminus E_{\pi(1)}|\bigr] \\
        & = \sum_{e\in \OPT(E)} \biggl(\PP[e\in E_{\pi(1)}] + \frac{1}{2}\PP[e\in E\setminus E_{\pi(1)}] \biggr) \\
        & = \bigg(\frac{1}{n}+\frac{1}{2}\cdot \frac{n-1}{n}\bigg)|\OPT(E)|\\
        & = \frac{n+1}{2n}|\OPT(E)|,
    \end{align*}
    where we used \cref{item:charging-i} for the first inequality, \cref{item:charging-ii,item:charging-iii} for the second inequality, and the fact that $\pi$ is taken uniformly at random for the second equality.

    We now prove the existence of the claimed charging function.
    To do so, we fix a permutation $\pi$ and aim to show the existence of a function $\gamma\colon \OPT(E)\times \ALG_\pi(E) \to [0,1]$ satisfying \cref{item:charging-i,item:charging-ii,item:charging-iii}.
    Similarly to the proof of \Cref{theo:deterministic-cardinality-matching}, we consider the edge set $E' \coloneqq \ALG_\pi(E)\cup \OPT(E) =(\ALG_\pi(E)\cap \OPT(E)) \cup (\ALG_\pi(E)\Delta \OPT(E))$.
    We will define $\gamma$ explicitly for three classes of pairs in $\OPT(E)\times \ALG_\pi(E)$; the following is the first one:
    \begin{enumerate}[label=(\arabic*)]
        \item For every $e\in \ALG_\pi(E)\cap \OPT(E)$, we define $\gamma(e,e)=1$.\label{item:gamma-def-1}
    \end{enumerate}
    It is straightforward that this function satisfies \cref{item:charging-i,item:charging-ii,item:charging-iii} for these edges.

    Since $\ALG_\pi(E)$ is maximal, the symmetric difference $\ALG_\pi(E)\Delta \OPT(E)$ consists of disjoint paths (of length at least two) and cycles that alternate between an edge in $\ALG_\pi(E)$ and an edge in $\OPT(E)$.
    
    We can have alternating paths and cycles with an even length and alternating paths with an odd length, where the first and last edges of the path have to be contained in $\OPT(E)$ due to the optimality of this set.
    We refer to all these structures as components and to a particular component as $C\subseteq (\ALG_\pi(E)\Delta \OPT(E))$.
    Observe that, for every component $C$ which is not an alternating path of odd length, we have $|\ALG_\pi(E)\cap C| = |\OPT(E)\cap C|$.
    Thus, denoting this common value by $m_C$, we can take $m_C$ distinct pairs $\{(e_i,f_i) \in (\OPT(E)\cap C) \times (\ALG_\pi(E)\cap C) \mid i\in [m_C]\}$ such that $\bigcup_{i\in [m_C]}\{e_i,f_i\} = C$.
    We can thus define $\gamma$ on pairs of edges in these components as follows.
    \begin{enumerate}[label=(\arabic*)]
    \setcounter{enumi}{1}
        \item For each component $C\subseteq (\ALG_\pi(E)\Delta \OPT(E))$  which is not an alternating path of odd length and each $i\in [m_C]$, we define $\gamma(e_i,f_i)=1$.\label{item:gamma-def-2}
    \end{enumerate}
    It is again straightforward that this function satisfies \cref{item:charging-i} for every $f\in \ALG_\pi(E) \cap C$ and \cref{item:charging-iii} for every $e\in \OPT(E) \cap C$, which also implies \cref{item:charging-ii} for every $e\in \OPT(E) \cap C$.

    For the components that are paths of odd length, we make use of the following claim, stating that at least two edges in $\OPT(E)\cap C$ belong to some agent other than $\pi(1)$.
    \begin{claim}\label{claim:odd-paths-owner}
        For every alternating path of odd length $C\subseteq (\ALG_\pi(E)\Delta \OPT(E))$, it holds that $|(\OPT(E)\cap C) \setminus E_{\pi(1)}| \geq 2$.
    \end{claim}
    \begin{proof}[Proof of Claim]
    \renewcommand{\qedsymbol}{$\blacksquare$}
    We fix an alternating path $C\subseteq (\ALG_\pi(E)\Delta \OPT(E))$  and denote its length by $2\ell+1$, so that $|\OPT(E)\cap C|=\ell+1$ and $|\ALG_\pi(E)\cap C|=\ell$.
    We first note that $|(\OPT(E)\cap C) \setminus E_{\pi(1)}| \geq 1$.
    If this were not the case, then we would have that $(\OPT(E)\cap C)\subseteq E_{\pi(1)}$ and $\ALG_\pi(E)\cap E_{\pi(1)}$ would not be a maximum-cardinality matching on $E_{\pi(1)}$, a contradiction.
    In what follows, we suppose towards a contradiction that $|(\OPT(E)\cap C) \setminus E_{\pi(1)}| = 1$ and proceed similarly to the proof of \Cref{claim:det-cardinality-matching-odd-paths} to reach a contradiction.
    Specifically, we denote by $e$ the unique edge in this set and by $i\in [n]\setminus \{1\}$ the agent such that $e\in E_{\pi(i)}$.
    Since $|\OPT_{\pi(1)}(E)\cap C|=\ell$, we must have $|\ALG_{\pi(1)}(E)\cap C|=\ell$ as well; otherwise, we would have again that $\ALG_{\pi(1)}(E)$ is not a maximum-cardinality matching on $E_{\pi(1)}$, a contradiction.
    Then, the edge $e$ separates the path $C$ into two disjoint paths $L$ and $R$ of even length (potentially $0$).
    Now, we define a set $X \subseteq E_{\pi(1)}$ by taking $\ALG_{\pi(1)}(E)$ and replacing the edges in $\ALG_{\pi(1)}(E) \cap L$ and $\ALG_{\pi(1)}(E) \cap R$ with the edges $L \setminus \ALG_{\pi(1)}(E) $ and $R \setminus \ALG_{\pi(1)}(E)$.
    Since $L$ and $R$ have even length, we have $|X| = |\ALG_{\pi(1)}(E)| = k_{\pi(1)}(E)$ and $X$ has no edge incident to $e$.
    Moreover, $ \smash{\bigcup_{j=2}^{i}\ALG_{\pi(j)}(E)} $ has no edge that is incident to $e$, i.e., $\smash{X \cup \bigcup_{j=2}^{i}\ALG_{\pi(j)}(E) \cup \{e\} \in \calF(G)}$.
    We can, therefore, increase the size of $\ALG_{\pi(i)}(E)$, while still ensuring the same number of edges in $\ALG_{\pi(1)}(E)$, i.e.,
    \begin{align*}
        \ALG_{\pi(i)}(E) \notin \arg\max\bigg\{|T|  \;\Big\vert\; &T \subseteq E_{\pi(i)}, \exists \ X \subseteq E_{\pi(1)}:\\
        &|X|=k_{\pi(1)}(E) \text{ and } T \cup X \cup \bigcup_{j=2}^{i-1}\ALG_{\pi(j)}(E) \in \calF(G) \bigg\},
    \end{align*}
    a contradiction.
    This concludes the proof of the claim.
    \end{proof}

    We now conclude the proof of the theorem using this claim.
    
    For an alternating path $C$ with odd length, we know that $|\ALG_\pi(E)\cap C| = |\OPT(E)\cap C|-1$.
    We write $m_C$ as a shorthand for $|\OPT(E)\cap C|$.
    Thanks to \Cref{claim:odd-paths-owner}, we know that there exist distinct edges $\bar{e},\tilde{e}\in (\OPT(E)\cap C)\setminus E_{\pi(1)}$.
    Thus, we can take $m_C-2$ distinct pairs $\{(e_i,f_i) \in (\OPT(E)\cap C) \times (\ALG_\pi(E)\cap C) \mid i\in [m_C-2]\}$ such that $\bigcup_{i\in [m_C-2]}\{e_i,f_i\} = C\setminus \{\bar{e},\tilde{e},\tilde{f}\}$ for some $\tilde{f}\in \ALG_\pi(E)\cap C$.
    We define $\gamma$ on pairs of edges in these components as follows.
    \begin{enumerate}[label=(\arabic*)]
    \setcounter{enumi}{2}
        \item For each component $C\subseteq (\ALG_\pi(E)\Delta \OPT(E))$  which is an alternating path of odd length, we define $\gamma(\bar{e},\tilde{f})=\gamma(\tilde{e},\tilde{f})=\frac{1}{2}$, and $\gamma(e_i,f_i)=1$ for each $i\in [m_C-2]$.\label{item:gamma-def-3}
    \end{enumerate}
    Since $\OPT(E)\cap C\cap E_{\pi(1)} \subseteq \{e_i: i\in [m_C-2]\}$, this function satisfies \cref{item:charging-i} for every $f\in \ALG_\pi(E) \cap C$, \cref{item:charging-ii} for every $e\in \OPT(E) \cap C$, and \cref{item:charging-iii} for every $e\in \OPT(E) \cap C \cap E_{\pi(1)}$.
    By setting $\gamma(e,f)=0$ for all pairs $(e,f)\in \OPT(E)\times \ALG_\pi(E)$ not covered by \cref{item:gamma-def-1,item:gamma-def-2,item:gamma-def-3}, we have thus constructed a function satisfying \cref{item:charging-i,item:charging-ii,item:charging-iii} for every $e\in C$ and every component $C$ of $E'=\ALG_\pi(E)\cup \OPT(E)$, so we conclude.
    \end{proof}

  \begin{figure}[t]
\centering
\begin{tikzpicture}

\node[circle, draw, minimum size=0.3cm, inner sep=0pt, line width=1pt] (v1) at (0,3) {};
\node[circle, draw, minimum size=0.3cm, inner sep=0pt, line width=1pt] (v2) at (0,2) {};
\node[circle, draw, minimum size=0.3cm, inner sep=0pt, line width=1pt] (v3) at (0,1) {};
\node[circle, draw, minimum size=0.3cm, inner sep=0pt, line width=1pt] (v4) at (0,0) {};

\node[circle, draw, minimum size=0.3cm, inner sep=0pt, line width=1pt] (w1) at (3,3) {};
\node[circle, draw, minimum size=0.3cm, inner sep=0pt, line width=1pt] (w2) at (3,2) {};
\node[circle, draw, minimum size=0.3cm, inner sep=0pt, line width=1pt] (w3) at (3,1) {};
\node[circle, draw, minimum size=0.3cm, inner sep=0pt, line width=1pt] (w4) at (3,0) {};

\draw[ultra thick, mylightblue] (v1) -- (w1);
\draw[ultra thick, mylightblue] (v2) -- (w2);
\draw[ultra thick, mylightblue] (v3) -- (w3);
\draw[ultra thick, mylightblue] (v4) -- (w4);

\draw[ultra thick, myred] (v1) -- (w2);
\draw[ultra thick, myred] (v2) -- (w3);
\draw[ultra thick, myred] (v3) -- (w4);
\draw[ultra thick, myred] (v4) -- (w1);

\draw[ultra thick, myblue] (v1) -- (w3);
\draw[ultra thick, myblue] (v2) -- (w4);
\draw[ultra thick, myblue] (v3) -- (w1);
\draw[ultra thick, myblue] (v4) -- (w2);

\draw[ultra thick, mygreen] (v1) -- (w4);
\draw[ultra thick, mygreen] (v2) -- (w1);
\draw[ultra thick, mygreen] (v3) -- (w2);
\draw[ultra thick, mygreen] (v4) -- (w3);

\node[circle, draw, minimum size=0.3cm, inner sep=0pt, line width=1pt] (u1) at (-1.5,3) {};
\node[circle, draw, minimum size=0.3cm, inner sep=0pt, line width=1pt] (u2) at (-1.5,2) {};
\node[circle, draw, minimum size=0.3cm, inner sep=0pt, line width=1pt] (u3) at (-1.5,1) {};
\node[circle, draw, minimum size=0.3cm, inner sep=0pt, line width=1pt] (u4) at (-1.5,0) {};

\node[circle, draw, minimum size=0.3cm, inner sep=0pt, line width=1pt] (x1) at (4.5,3) {};
\node[circle, draw, minimum size=0.3cm, inner sep=0pt, line width=1pt] (x2) at (4.5,2) {};
\node[circle, draw, minimum size=0.3cm, inner sep=0pt, line width=1pt] (x3) at (4.5,1) {};
\node[circle, draw, minimum size=0.3cm, inner sep=0pt, line width=1pt] (x4) at (4.5,0) {};

\draw[ultra thick, myorange] (v1) -- (u1);
\draw[ultra thick, myorange] (v2) -- (u2);
\draw[ultra thick, myorange] (v3) -- (u3);
\draw[ultra thick, myorange] (v4) -- (u4);
\draw[ultra thick, myorange] (x1) -- (w1);
\draw[ultra thick, myorange] (x2) -- (w2);
\draw[ultra thick, myorange] (x3) -- (w3);
\draw[ultra thick, myorange] (x4) -- (w4);

\end{tikzpicture}
\caption{A cardinality matching instance with $n=5$ where the analysis of \nalgrandgreedybyagent\ is tight. Edges of the same color belong to the same agent.}
\label{fig:tight-example-random-greedy-by-agent}
\end{figure}
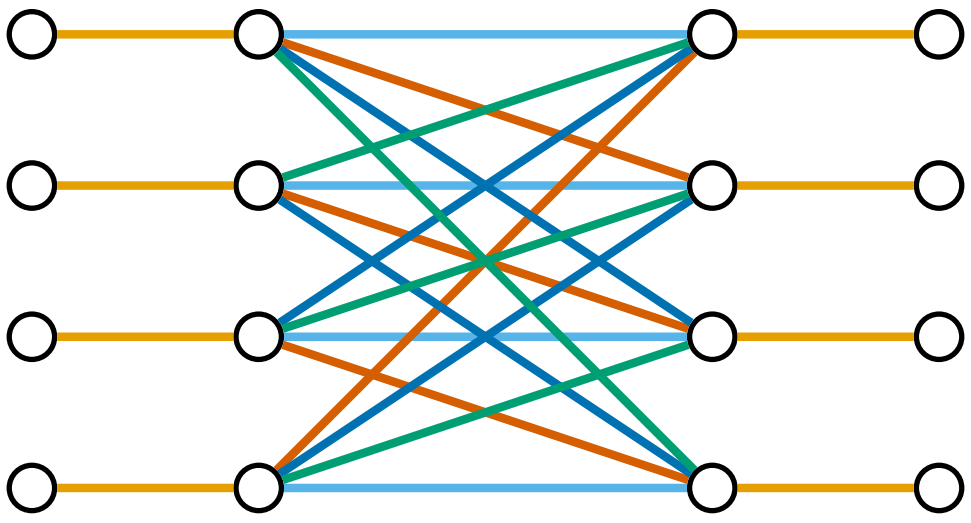

\changed{We finally show that this analysis is tight for $n\geq 2$.}
Consider a graph $G = \bigl(X \cup V, \bigcup_{a \in [n]} E_a\bigr)$, with $ X = \{u_1,\dotsc,u_{2n-2}\} $ and $V = \{v_1,\dotsc,v_{2n-2}\}$, such that the subgraph $(X, \bigcup_{a \in [n-1]} E_a)$ consists of a complete bipartite graph with $n-1$ nodes on each side where the edge set is partitioned into $n-1$ edge-disjoint matchings $E_1,\dotsc,E_{n-1}$, \changed{and the last agent owns}
\[
    E_n = \{ \{u_p,v_p\} \mid p \in [2n-2] \}.
\]
\changed{The instance is illustrated for $n=5$ in} \Cref{fig:tight-example-random-greedy-by-agent}\changed{.}
\changed{With probability $\frac{1}{n}$, the first agent in the random permutation is agent $n$ and the mechanism selects the $2n-2$ edges in $E_n$.}
\changed{With the remaining probability $\frac{n-1}{n}$, the first agent is some agent $a \in [n-1]$ and the mechanism selects only the $n-1$ edges in $E_a$.}
Denoting the outcome of \nalgrandgreedybyagent\ on this graph by $\ALG(E)$, we obtain
\[
    \changed{\frac{|\OPT(E)|}{\EE[|\ALG(E)|]} = \frac{2n-2}{\frac{1}{n}(2n-2) + \frac{n-1}{n}(n-1)} = \frac{2n}{n+1}.}
\]

\section{Concluding Remarks}

In this paper, we studied mechanisms without money for selecting \changed{subsets} of items owned by strategic agents in combinatorial domains captured by \nicesys.
We provided strategyproof mechanisms with improved approximation guarantees for settings that generalize previously studied domains \changed{by} allowing arbitrary item ownership.

Our main results are driven by a simple reduction that transforms approximately strategyproof \changed{mechanisms, where agents can gain by at most} a bounded factor from \changed{hiding items, into} fully strategyproof mechanisms \changed{while losing only the same factor in approximation}.
Combined with bucketing, lexicographic optimization, and subsampling, this yields a constant-factor \changed{mechanism} for a broad class of systems, including $b$-matchings, intersections of SBO matroids, and unit interval scheduling.
\changed{We also obtained a} logarithmic approximation for \changed{multi-demand GAP with} arbitrary item ownership \changed{and refined the picture for} cardinality matching, improving \changed{on the} simple greedy $2$-approximation \changed{and exhibiting} a strict separation between deterministic and randomized mechanisms for two agents.

Beyond tightening the gaps that remain, \changed{we believe that the reduction to strategyproofness, together with bucketing and subsampling, is interesting on its own and deserves further exploration in other mechanism design settings.}
Natural next steps include \changed{broader assignment-type problems}, $2$-systems, and general independence systems with unit weights.
\changed{Another natural direction is to strengthen the model to allow further deviations by the agents; e.g., by allowing them to underreport weights.}

\printbibliography

\end{document}